\documentclass[10pt,letterpaper]{article}
\usepackage[T1]{fontenc}
\usepackage[utf8]{inputenc}
\usepackage[margin=1.02in,top=.8in,bottom=.85in]{geometry}
\usepackage{amsmath,amssymb,amsthm}
\usepackage{lmodern}
\usepackage{microtype,graphicx,booktabs}
\usepackage[font=small,labelfont=bf,labelsep=period]{caption}
\usepackage{tikz}
\usetikzlibrary{arrows.meta,shapes.geometric,positioning,calc}
\usepackage[round,authoryear]{natbib}
\usepackage{url}
\usepackage{float,flafter,placeins}
\usepackage{hyperref}
\definecolor{deep}{HTML}{153A50}
\definecolor{accent}{HTML}{00685E}
\hypersetup{colorlinks=true,allcolors=deep,pdfencoding=auto,
  pdftitle={Tight Round-Trip Loss Bounds for Metric and Asymmetric TSP with Heatmap Predictions},
  pdfauthor={Hong Li}}
\theoremstyle{plain}
\newtheorem{theorem}{Theorem}
\newtheorem{lemma}[theorem]{Lemma}
\newtheorem{corollary}[theorem]{Corollary}
\newtheorem{proposition}[theorem]{Proposition}
\theoremstyle{definition}
\newtheorem{definition}{Definition}
\newtheorem{remark}[theorem]{Remark}
\title{\bfseries Tight Round-Trip Loss Bounds for Metric\\and Asymmetric TSP with Heatmap Predictions}
\author{Hong Li\\[2pt]
  \small School of Mathematics and Statistics, Yunnan University\\
  \small \texttt{honglimath@126.com}}
\date{}
\begin{document}
\maketitle
\begin{abstract}
\noindent Neural solvers for the traveling salesperson problem (TSP) often output a heatmap, a score in $[0,1]$ for every pair of cities, and a decoder turns the scores into a tour. We ask how much extra cost imperfect scores force on a decoder. Fix any tour $T$ as a reference, and give a pair of cities the label one if $T$ travels directly between them and zero otherwise. The \emph{round-trip squared loss} of the heatmap against $T$ sums the squared differences between scores and labels, each weighted by the cost of traveling between the two cities and back. We give a polynomial-time decoder whose tour costs at most the cost of $T$ plus this loss, for every tour $T$. This holds for metric costs, both symmetric and asymmetric (depending on the direction of travel). No polynomial-time decoder can lower the constant one in front of the loss unless $\mathrm{NP}=\mathrm{RP}$, even when every score is zero or one and the pairs scored one form paths on an optimal tour. For symmetric costs, our bound improves the absolute-error guarantee of Eli\'a\v{s}, Grandoni, Polak and Vercesi (ICML~2026), and their factor of two cannot be lowered either.
\end{abstract}

\section{Introduction}
In the traveling salesperson problem (TSP) we are given $n$ cities and the cost of traveling between every two of them, and we seek a \emph{tour}, a cyclic order that visits every city once, of minimum total cost. We assume throughout that the costs satisfy the triangle inequality, as shortest travel times in a road network do. If the cost of each trip equals the cost of the reverse trip, the problem is the (symmetric) metric TSP. If costs may depend on the direction of travel, as with one-way streets, the problem is the asymmetric TSP (ATSP).

\subsection{Heatmaps and decoders}\label{sec:intro-heatmaps}
Many learning-based solvers for TSP work in two steps. First, a neural network, trained by supervised, reinforcement or unsupervised learning, assigns scores in $[0,1]$ to pairs of cities; pairs that the network does not consider receive score zero. The matrix of these scores, with one row per departure city and one column per arrival city, is called a \emph{heatmap}, and a large score indicates that the network considers the pair promising for a short tour \citep{joshi,fu,dimes,difusco,utsp}. Second, a procedure that we call a \emph{decoder} turns the scores and the costs into a tour. Decoders range from greedy construction and beam search \citep{joshi} to Monte Carlo tree search (MCTS) guided by the scores \citep{fu,dimes,difusco}.

A strong search can compensate for weak scores, so it is hard to tell how much the heatmap contributes. \citet{xia} find that MCTS guided by a heatmap computed from distances alone can outperform learned heatmaps; they argue that the surrogate losses used to train heatmaps lack theoretical validation and call for more theoretically sound ways of generating heatmaps. \citet{zhou} similarly find that, on symmetric instances, much of the performance comes from MCTS rather than from the learned heatmap, and develop a heatmap and search pipeline for ATSP. These findings raise a basic question: what can a decoder guarantee about the cost of its tour in terms of the quality of the scores? \citet{elias} established such a guarantee for symmetric costs. We give a tight answer that also covers asymmetric costs.

Figure~\ref{fig:ring-scores}(a) shows five cities on a one-way ring road. We can travel only along the arrows, and each step takes one minute. The cost of traveling from one city to another is the time along the ring, so going from city~1 to city~2 takes one minute, while going from city~2 back to city~1 takes four minutes, through cities 3, 4 and~5. Panel~(b) shows a heatmap. Row~1 favors city~2. In the boxed row~2, column~1 has a higher score than column~3. Starting at city~1 and always moving to the next city with the highest score gives $1,2,1$, which returns to the start with three cities unvisited, although every row of scores sums to one like a probability distribution.

\begin{figure}[!htb]
\centering
\begin{tikzpicture}[font=\small,>=Stealth]
  \begin{scope}[xshift=-3.3cm]
    \foreach \city/\angle in {1/90,2/18,3/-54,4/-126,5/162}{
      \node[circle,draw=deep,inner sep=1.8pt,minimum size=5.8mm]
        (c\city) at (\angle:1.21) {$\city$};
    }
    \foreach \departure/\arrival in {1/2,3/4,4/5,5/1}{
      \draw[-{Stealth[length=5pt]},deep,line width=.8pt] (c\departure) -- (c\arrival);
    }
    \draw[-{Stealth[length=6pt]},accent,line width=1.65pt] (c2) -- (c3);
    \node[font=\footnotesize,align=center] at (0,0) {one minute\\per step};
  \end{scope}
  \begin{scope}[xshift=1.35cm,x=.68cm,y=-.42cm]
    \node[font=\footnotesize] at (2,-3.65) {Next city};
    \node[font=\footnotesize,anchor=east] at (-1.36,0) {From};
    \foreach \idx/\city in {0/1,1/2,2/3,3/4,4/5}{
      \node at (\idx,-2.82) {$\city$};
      \node at (-.88,\idx-2) {$\city$};
    }
    \foreach \col/\row/\cellfill/\cellink/\entry in {
        0/0/black!5/black/--,1/0/accent!80!black/white/1,2/0/black!5/black/0,3/0/black!5/black/0,4/0/black!5/black/0,
        0/1/accent!47/black/0.6,1/1/black!5/black/--,2/1/accent!26/black/0.4,3/1/black!5/black/0,4/1/black!5/black/0,
        0/2/black!5/black/0,1/2/black!5/black/0,2/2/black!5/black/--,3/2/accent!80!black/white/1,4/2/black!5/black/0,
        0/3/black!5/black/0,1/3/black!5/black/0,2/3/black!5/black/0,3/3/black!5/black/--,4/3/accent!80!black/white/1,
        0/4/accent!80!black/white/1,1/4/black!5/black/0,2/4/black!5/black/0,3/4/black!5/black/0,4/4/black!5/black/--
      }{
      \fill[\cellfill] (\col-.48,\row-2.47) rectangle (\col+.48,\row-1.53);
      \node[text=\cellink] at (\col,\row-2) {\entry};
    }
    \draw[deep,line width=.65pt,rounded corners=1pt]
      (-1.30,-1.49) rectangle (4.52,-.51);
  \end{scope}
  \node[font=\small] at (-3.30,-1.65) {\textbf{(a)}\; One-way roads};
  \node[font=\small] at (2.30,-1.65) {\textbf{(b)}\; Heatmap};
\end{tikzpicture}
\caption{(a) One lap of the ring visits all five cities; Section~\ref{sec:reference} uses this tour as the reference. From city~2 it follows the bold arrow to city~3. (b) In the boxed row, returning to city~1 scores $0.6$ and continuing to city~3 scores $0.4$. A dash marks a move to the same city.}
\label{fig:ring-scores}
\end{figure}

\subsection{Measuring errors against a reference tour}\label{sec:reference}
To say how accurate a heatmap is, we must specify which tour it should have predicted. Choose any tour $T$ on the instance and call it the \emph{reference tour}. A pair of cities has label one if $T$ travels directly from the first to the second, and label zero otherwise, and the extra cost of the decoder's tour is measured against the cost of $T$. The decoder receives only the costs and the scores, never $T$. In an analysis we may take $T$ to be an optimal tour, and in experiments a tour found by a solver. Since two equally short tours may use different pairs, the same heatmap can look accurate against one and inaccurate against the other.

Take the clockwise lap in Figure~\ref{fig:ring-scores}(a) as the reference. It costs five minutes, the least possible since every tour makes at least five one-minute steps. From city~2 the reference continues to city~3. In the boxed row, this move scores $0.4$ against its label one, and the return to city~1 scores $0.6$ against its label zero. Both errors have size $0.6$, and they must be converted into minutes before they can be compared with the cost of a tour.

For symmetric costs, \citet{elias} measure the error of a heatmap against a tour $T$ by summing, over all pairs of cities, the travel cost of the pair times the absolute difference between its score and its label. Their decoder includes each pair independently with probability equal to its score, and turns the sampled pairs into a tour with a variant of the algorithm of \citet{christofides}. The expected cost of its tour is at most the cost of $T$ plus twice this error, for every tour $T$, and they give instances showing that the factor two cannot be improved for this decoder. They also show that, unless $\mathrm P=\mathrm{NP}$, no deterministic polynomial-time algorithm can replace the factor two by a constant below $1/122$ when $T$ is optimal. One way to see a limit of this kind is to set all scores to zero: the error then equals the cost of $T$, so such a guarantee would approximate metric TSP within a factor below $123/122$, which is NP-hard \citep{karpinski}. This leaves open whether some other polynomial-time decoder could achieve a factor below two. Directed costs raise a further question. For the missed move from city~2 to city~3 in Figure~\ref{fig:ring-scores}, should a decoder be charged for the one-minute trip there, the four-minute trip back, or both?

\subsection{The round-trip loss and our results}\label{sec:results}
Suppose a decoder keeps the pairs with high scores and these form two separate cycles. To visit both cycles in one closed walk, that is, a route that returns to its start, we can leave the first cycle, go around the second, and come back. This connection costs both the trip out and the trip back. The walk may visit a city more than once; keeping each city at its first visit and going directly to the next kept city does not increase the cost, by the triangle inequality. This operation is called \emph{shortcutting}. Our bound charges every prediction error the cost of such a round trip.

\paragraph{Notation.}
Let $V$ be the set of $n\ge3$ cities. In the undirected model (symmetric costs), $E$ is the set of unordered pairs of distinct cities, and the heatmap gives one score per unordered pair. In the directed model, $E$ is the set of ordered pairs $(i,j)$ of distinct cities, and $(i,j)$ means traveling from $i$ to $j$. We call the elements of $E$ \emph{edges} in both models. Each edge $e$ has a cost $c_e>0$ and a score $p_e\in[0,1]$, and the costs satisfy the triangle inequality. For an edge $e$, let $\bar e$ be the reverse edge: $\bar e=(j,i)$ if $e=(i,j)$ in the directed model, and $\bar e=e$ in the undirected model. The \emph{round-trip cost} of $e$ is
\[
  w_e=c_e+c_{\bar e},
\]
which equals $2c_e$ in the undirected model. A tour is a set $T\subseteq E$ of $n$ edges forming one cycle through all cities, directed in the directed model. Its labels are $y_e(T)=1$ if $e\in T$ and $y_e(T)=0$ otherwise; we write $y_e$ when $T$ is clear. For a set of edges, $c(\cdot)$ denotes the sum of their costs; for example, $c(T)$ is the cost of the tour $T$. Let $\mathrm{OPT}$ be the minimum cost of a tour and $\mathcal T^\star$ the set of tours of cost $\mathrm{OPT}$. The costs and scores given to a decoder are rational numbers.

\begin{definition}[Round-trip losses]\label{def:losses}
The \emph{round-trip squared loss} and the \emph{round-trip absolute loss} of the heatmap $p$ against a tour $T$ are
\begin{equation}\label{eq:losses}
 L_2(p,T)=\sum_{e\in E}w_e\,(p_e-y_e)^2
 \qquad\text{and}\qquad
 L_1(p,T)=\sum_{e\in E}w_e\,|p_e-y_e| .
\end{equation}
\end{definition}

Both losses are measured in units of cost. In Figure~\ref{fig:ring-scores}(b), every score outside the boxed row equals its label, and the boxed row has two errors of size $0.6$. The edges $(2,1)$ and $(2,3)$ both have round-trip cost five minutes, one lap of the ring. The loss is therefore $L_2(p,T)=5\,(0.6^2+0.6^2)=3.6$ minutes.

\begin{theorem}[Upper bound]\label{thm:upper}
In both models, there is a polynomial-time decoder that, given the costs and the heatmap $p$, returns a tour $H$ such that
\[
   c(H)\le c(T)+ L_2(p,T) \qquad\text{for every tour }T .
\]
\end{theorem}

In Figure~\ref{fig:ring-scores} the clockwise lap costs five minutes, so Theorem~\ref{thm:upper} promises a tour of cost at most $5+3.6=8.6$ minutes. Any tour, traveled along the arrows, returns to its start after a whole number of laps, so its cost is a multiple of five. The next possible cost after five is ten. The decoder must therefore return an optimal tour despite the misleading score in row~2.

To state the lower bound we recall a complexity class. $\mathrm{RP}$ is the class of decision problems that have a polynomial-time randomized algorithm which always rejects instances whose answer is no and accepts instances whose answer is yes with probability at least one half. It is widely believed that $\mathrm{NP}\ne\mathrm{RP}$.

\begin{theorem}[Lower bound]\label{thm:lower}
Fix a constant $\alpha\in[0,1)$, and suppose that a polynomial-time decoder, possibly randomized, always returns a tour $H$ and, on every instance,
\[
   \mathbb{E}[c(H)]\le\mathrm{OPT}+\alpha\min_{T\in\mathcal T^\star}L_2(p,T),
\]
where the expectation is over the decoder's random choices. Then $\mathrm{NP}=\mathrm{RP}$. If the decoder is deterministic, then $\mathrm P=\mathrm{NP}$. The same holds with $L_1$ in place of $L_2$. In both models this remains true on instances with symmetric costs in which every score is zero or one and the edges with score one form vertex-disjoint paths of three edges that together contain every city and all lie on a single optimal tour.
\end{theorem}

The lower bound compares with the optimal tour of smallest loss. Since Theorem~\ref{thm:upper} holds for every reference tour, the two theorems together show that the constant one in front of the loss is best possible.

The squared loss never exceeds the absolute loss: each error has size at most one, and squaring such a number can only decrease it. Hence $L_2(p,T)\le L_1(p,T)$. It also charges fractional errors less: on every edge, the squared charge equals the absolute charge multiplied by the size of the error, so a hedged score of $1/2$, for instance, is charged half as much. The error measure of \citet{elias} described in Section~\ref{sec:reference} is $\eta(p,T)=\sum_e c_e\,|p_e-y_e|$. In the undirected model $w_e=2c_e$, so $L_1(p,T)=2\eta(p,T)$. Together with Theorem~\ref{thm:lower}, this settles the constant in the bound of \citet{elias}.

\begin{corollary}[The factor two for the absolute error]\label{cor:absolute}
For symmetric costs, the decoder of Theorem~\ref{thm:upper} returns a tour of cost at most $c(T)+2\eta(p,T)$ for every tour $T$. Unless $\mathrm{NP}=\mathrm{RP}$, no polynomial-time decoder guarantees expected cost at most $\mathrm{OPT}+2\alpha\min_{T\in\mathcal T^\star}\eta(p,T)$ for a constant $\alpha<1$.
\end{corollary}
\begin{proof}
The first statement follows from $L_2\le L_1=2\eta$. For the second, apply Theorem~\ref{thm:lower} with the loss $L_1=2\eta$.
\end{proof}

The measure $\eta$ charges each error only the cost of its own edge, that is, of the trip there. For symmetric costs this is half the round trip, and Corollary~\ref{cor:absolute} shows that the factor two is then the right one. For asymmetric costs, no constant factor suffices.

\begin{proposition}[Charging only the trip there]\label{prop:oneway}
Fix a constant $C\ge0$. Unless $\mathrm{NP}=\mathrm{RP}$, no polynomial-time decoder, possibly randomized, guarantees $\mathbb{E}[c(H)]\le\mathrm{OPT}+C\min_{T\in\mathcal T^\star}\eta(p,T)$ on every instance of the directed model. This remains true on instances in which every score is zero or one and the edges with score one form vertex-disjoint paths of three edges that together contain every city and all lie on a single optimal tour.
\end{proposition}

For the question raised at the end of Section~\ref{sec:reference}, this means that charging the trip there is not enough, while by Theorem~\ref{thm:upper} charging the round trip is. Appendix~\ref{app:oneway} proves the proposition by a short reduction from the Hamiltonian cycle problem in directed graphs. There, the reference is an optimal tour built from a Hamiltonian cycle, and every error against it is a missed edge of cost one whose reverse is expensive. Hence the proposition also holds with squared errors and with any fixed weight that depends only on the cost of the edge itself.

For learning, the most useful form of Theorem~\ref{thm:upper} averages over instances. Write $p(I)$ for the heatmap that a model produces on instance $I$.

\begin{corollary}[A training objective]\label{cor:training}
Let $I$ be a random instance and $T$ a random reference tour of $I$, and assume that $\mathbb{E}\bigl[\sum_{e\in E(I)}w_e\bigr]<\infty$. The decoder of Theorem~\ref{thm:upper} satisfies
\[
 \mathbb{E}\bigl[c(H)-c(T)\bigr]\le\mathbb{E}\bigl[L_2(p(I),T)\bigr].
\]
For a fixed instance, let $z_e$ be the probability, given the instance, that $T$ contains the edge $e$. Then
\[
 \mathbb{E}_T[L_2(p,T)]=\sum_e w_e\,z_e(1-z_e)+\sum_e w_e\,(p_e-z_e)^2,
\]
which, over all $p\in[0,1]^E$, is minimized exactly by the scores $p_e=z_e$.
\end{corollary}
\begin{proof}
The inequality follows from Theorem~\ref{thm:upper} by taking expectations. For the identity, $y_e(T)$ equals one with probability $z_e$, so $\mathbb{E}[(p_e-y_e)^2]=z_e(1-p_e)^2+(1-z_e)p_e^2=z_e(1-z_e)+(p_e-z_e)^2$. Multiply by $w_e>0$ and sum over $e$.
\end{proof}

Thus training a model to minimize the round-trip squared loss against solver tours minimizes an upper bound on the expected excess cost of our decoder, and the scores that minimize the expected loss are the frequencies with which the reference tours use each edge.

\subsection{Overview of the proofs}\label{sec:overview}
\paragraph{The upper bound.}
In Figure~\ref{fig:ring-scores}, always moving to the next city with the highest score closed a cycle too early. Our decoder allows several cycles from the start and joins them afterwards. It first picks a \emph{cycle cover}, a set of edges in which every city has exactly one successor and one predecessor (two neighbors, for symmetric costs). Such a set consists of one or more separate cycles. The decoder then joins the cycles by round trips, as described at the beginning of Section~\ref{sec:results}.

To compare the result with a reference tour $T$, note that $T$ itself shows how to join the cycles: whenever $T$ moves from one cycle to another along an edge $e$, the decoder can make the same move and come back, at cost $c_e+c_{\bar e}$. The tour $T$ also pays $c_e$ for this edge, so the decoder pays only $c_{\bar e}$ more. Comparing the two edge by edge, Lemma~\ref{lem:patching} shows that the decoder's tour costs more than $T$ by at most $c_e$ for every edge $e$ that the cycle cover uses and $T$ does not, plus $c_{\bar e}$ for every edge $e$ that $T$ uses and the cycle cover does not. Every edge on which the two disagree thus costs one direction of travel.

The decoder must pick its cycle cover without knowing $T$, and a single cycle cover may fail to keep the cost of these disagreements within the loss for every possible reference. With three cities and directed costs, for instance, the only cycle covers are the two tours around the triangle in opposite directions, and whichever one the decoder picks, the reference may be the other one, which disagrees with it on every edge (Figure~\ref{fig:game-triangle}). A random choice does better. To see why, imagine for a moment that the reference tour is drawn at random and that the decoder knows how. The decoder can then draw its cycle cover independently in the same way. If the reference uses an edge $e$ with probability $z$, so does the cycle cover. With probability $z(1-z)$ only the cycle cover uses $e$, which costs $c_e$, and with the same probability only the reference uses it, which costs $c_{\bar e}$. The expected cost of disagreeing on $e$ is therefore $w_ez(1-z)$. The squared loss always pays at least this much in expectation: a score $p_e$ compared with a label that equals one with probability $z$ has expected squared error $z(1-z)+(p_e-z)^2$, which is at least $z(1-z)$ whatever the score. So copying the reference keeps the expected extra cost within the expected loss.

But the reference is fixed, not random, and the decoder does not know it. The minimax theorem of game theory removes both assumptions: it gives one distribution over cycle covers that is good against every reference tour at once (Lemma~\ref{lem:minimax}), and a linear program computes it. The decoder builds a tour from every cycle cover that this distribution can pick and returns the cheapest one. Remark~\ref{rem:why-squared} explains why we use the squared error: among all ways of charging an edge for its error that pay for the disagreements above, it charges the least when each score equals the probability $z$.

\paragraph{The lower bound.}
The lower bound shows that the extra cost allowed by Theorem~\ref{thm:upper} is needed, even for heatmaps that are correct except at a few places. Cut an optimal tour into short paths, give score one to every pair of consecutive cities within a path, and give score zero to all other pairs. Measured against this optimal tour, the only errors are the pairs that join the end of one path to the start of the next. Each of them has label one and score zero, and with symmetric costs the loss charges it twice its cost. If these joining pairs cost $J$ in total, the loss is $2J$. Theorem~\ref{thm:upper} then promises a tour of cost at most $\mathrm{OPT}+2J$: the optimal tour spends $J$ on joining the paths, and the decoder may spend up to $3J$.

We build such instances from three-dimensional matching. There, a list of triples of elements is given, and one seeks disjoint triples that together cover as many elements as possible. It is NP-hard to tell apart instances in which all elements can be covered from instances in which at most a constant fraction below one can be covered \citep{petrank}. Our instances place the cities in a graph that contains two vertices $u$ and $v$ and many routes from $u$ to $v$, each of cost $D$. Two of the predicted paths lead from $v$ to a hub and from the hub to $u$, so that every route closes into a loop. The remaining predicted paths form cycles, and a route that meets a cycle at a single vertex connects all of its paths. If all elements can be covered, some route meets every cycle. If every choice of disjoint triples leaves many elements uncovered, every route meets only a small part of the cycles. The remaining cycles must then be reached by detours there and back, and the detours cost nearly $2D$ in total. Joining therefore costs about $D$ in the first case and nearly $3D$ in the second. In the first case the loss is about $2D$, so a decoder that used only a fraction $\alpha<1$ of the loss would spend about $(1+2\alpha)D$ or less on joining, clearly below $3D$, and the cost of its tour would tell the two cases apart.

\paragraph{Organization.}
Section~\ref{sec:related} reviews related work. Section~\ref{sec:decoder} describes the decoder and proves Theorem~\ref{thm:upper}. Section~\ref{sec:lower} explains the construction behind Theorem~\ref{thm:lower}, and Section~\ref{sec:conclusion} concludes. Appendix~\ref{app:lp} shows how to compute the decoder in polynomial time, Appendix~\ref{app:lower} proves Theorem~\ref{thm:lower}, and Appendix~\ref{app:oneway} proves Proposition~\ref{prop:oneway}.

\section{Related work}\label{sec:related}
\paragraph{Heatmaps for TSP.}
\citet{joshi} train a graph convolutional network on optimal tours to predict, for each pair of cities, the probability that the pair is consecutive in the tour, and they decode with greedy and beam search. \citet{fu} build heatmaps for large instances from a small pre-trained model and use them to guide MCTS. Later models obtain heatmaps by meta-learning a continuous parameterization of the solution space \citep{dimes}, by graph-based diffusion \citep{difusco}, and by unsupervised training with a surrogate loss \citep{utsp}. As discussed in Section~\ref{sec:intro-heatmaps}, \citet{xia} and \citet{zhou} find in their experiments that the search often matters more than the heatmap. \citet{lin2026heataco} decode heatmaps with a max--min ant system, also for ATSP, and relate the variation in its performance to measurable properties of the heatmap. Corollary~\ref{cor:training} gives a training objective that bounds the excess cost of a decoder and is minimized when every score equals the frequency with which the reference tours use the edge.

\paragraph{Algorithms with predictions.}
This line of work relates the performance of an algorithm to the error of a learned prediction \citep{mitzenmacher}, with early examples for caching \citep{lykouris} and for ski rental and scheduling \citep{purohit}. For TSP, several works concern the online problem, in which requests arrive over time and the predictions typically describe the future requests \citep{bernardini,gouleakis,bampis}. \citet{antoniadis} study offline NP-hard problems of selecting a set of elements, such as vertex cover and Steiner tree, when a predicted solution is given, and measure the error of the prediction by the total weight of the elements it wrongly includes and of those it misses, compared with an optimal solution. Closest to our work, \citet{elias} bound the cost of a tour decoded from a symmetric TSP heatmap by the cost-weighted absolute error, as described in Section~\ref{sec:reference}. Their main decoder runs in $O(n^3)$ time, they give a faster variant with a larger constant, and they compare their decoders experimentally on heatmaps produced by several learned models. Theorem~\ref{thm:upper} replaces the absolute error by the squared error and applies to asymmetric costs. Their factor two is tight for their decoder, and Corollary~\ref{cor:absolute} shows that, unless $\mathrm{NP}=\mathrm{RP}$, no polynomial-time decoder can improve it.

\paragraph{Cycle covers and ATSP.}
Joining the cycles of a minimum-cost cycle cover is a classical heuristic for ATSP \citep{karp1979}, and computing cycle covers repeatedly gives a $\log_2 n$-approximation algorithm \citep{frieze1982}. Constant-factor approximation algorithms for ATSP exist \citep{stv} but are considerably more involved. Our decoder needs none of them: it chooses its cycle covers using the heatmap, and the loss pays for joining their cycles.

\paragraph{Minimax arguments and scoring rules.}
We choose cycle covers with the minimax theorem \citep{vonneumann}. The argument is closely related to the robust Bayesian decision theory of \citet{grunwald}, which studies decisions that are good against every distribution chosen by an adversary. To compute the choice we reduce the game to edge probabilities, as \citet{fathony} do for adversarial games over bipartite matchings. When a probability is forecast for an event that either happens or not, the squared difference between the forecast and the zero-one outcome is a strictly proper scoring rule: its expected value is minimized by forecasting the true probability \citep{brier1950,gneiting}. This property underlies Corollary~\ref{cor:training} and Remark~\ref{rem:why-squared}.

\paragraph{Hardness.}
Theorem~\ref{thm:lower} starts from the gap version of three-dimensional matching with at most three occurrences per element due to \citet{petrank}, and amplifies the gap by a substitution adapted from \citet{couetoux}, who use it for the maximum labeled path problem: in a directed acyclic graph whose vertices carry labels, find a path that collects as many different labels as possible.

\section{Decoding a heatmap}\label{sec:decoder}
The decoder sees the costs and the scores but not the reference tour. It optimizes over cycle covers, which are easier to handle than tours, and then pays for turning a cycle cover back into a tour.

\subsection{Cycle covers and how to join their cycles}
In the directed model, a \emph{cycle cover} is a set of $n$ edges in which every city has exactly one outgoing and one incoming edge. Such a set splits into vertex-disjoint directed cycles, and a cycle may have length two, consisting of $(i,j)$ and $(j,i)$. In the undirected model, a cycle cover is a set of edges in which every city has exactly two incident edges; it splits into vertex-disjoint cycles of length at least three, and is also called a 2-factor. We write $\mathcal{F}$ for the set of cycle covers in the model at hand. Every tour is a cycle cover with a single cycle.

\begin{figure}[!htb]
\centering
\begin{tikzpicture}[x=1cm,y=1cm,font=\small,
  city/.style={circle,draw=black,fill=white,minimum size=4.5pt,inner sep=0pt},
  arc/.style={-{Stealth[length=4.6pt]},draw=deep,line width=.75pt},
  link/.style={-{Stealth[length=5.5pt]},draw=accent,dashed,line width=.95pt}]
  \foreach \id/\x/\y in {a/0/.65,b/0/-.65,u/1.75/0,v/5.1/0,d/6.85/.65,e/6.85/-.65}
    \node[city] (\id) at (\x,\y) {};
  \foreach \start/\finish in {a/b,b/u,u/a,v/e,e/d,d/v}
    \draw[arc] (\start) -- (\finish);
  \draw[link] (u) to[out=28,in=152] node[above=1.5pt,pos=.5] {$e:\ c_e$} (v);
  \draw[link] (v) to[out=208,in=332] node[below=1.5pt,pos=.5] {$\bar e:\ c_{\bar e}$} (u);
\end{tikzpicture}
\caption{A cycle cover $F$ with two directed cycles. The dashed edge $e$ leads from the left cycle to the right one, and $\bar e$ leads back. Together they keep the numbers of incoming and outgoing edges equal at both endpoints, so a closed walk can use each displayed edge once, at cost $c(F)+c_e+c_{\bar e}=c(F)+w_e$.}
\label{fig:patching}
\end{figure}
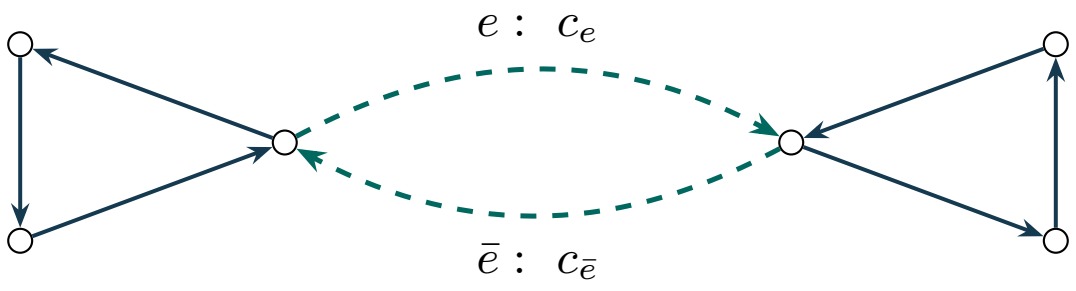

To join two cycles of a cycle cover $F$, add an edge $e$ from a city on the first cycle to a city on the second, together with its reverse $\bar e$ (Figure~\ref{fig:patching}). In the directed model this keeps the number of incoming edges equal to the number of outgoing edges at every city. In the undirected model it adds two copies of the same edge and keeps every degree even. To join all cycles, treat each cycle as a single node, and give the link between two nodes the cost $\min\{w_e\}$ over edges $e$ from a city of one cycle to a city of the other. A minimum spanning tree on these nodes is a cheapest set of links that connects all cycles. For every link of the tree, add to $F$ an edge $e$ attaining its cost together with $\bar e$ (two copies of $e$ in the undirected model). The resulting graph is connected, and at every city the number of incoming edges equals the number of outgoing edges (every degree is even), so it has a closed walk that uses every edge exactly once, an \emph{Euler circuit}. Shortcutting this circuit gives a tour, which we denote by $H(F)$. Given all costs, $H(F)$ can be computed in $O(n^2)$ time.

Now compare a cycle cover $F$ with a reference tour $T$. Charge every edge that $F$ uses and $T$ does not its own cost $c_e$, and every edge that $T$ uses and $F$ does not the cost $c_{\bar e}$ of its reverse. In the directed model an edge counts as shared only if $F$ and $T$ use it in the same direction. The next lemma shows that these charges pay for joining the cycles of $F$.

\begin{lemma}[Cost of joining the cycles]\label{lem:patching}
For every $F\in\mathcal{F}$ and every tour $T$,
\[
 c(H(F))-c(T)\le \Delta(F,T),\qquad\text{where}\qquad
 \Delta(F,T)=\sum_{e\in F\setminus T} c_e + \sum_{e\in T\setminus F} c_{\bar e}.
\]
\end{lemma}

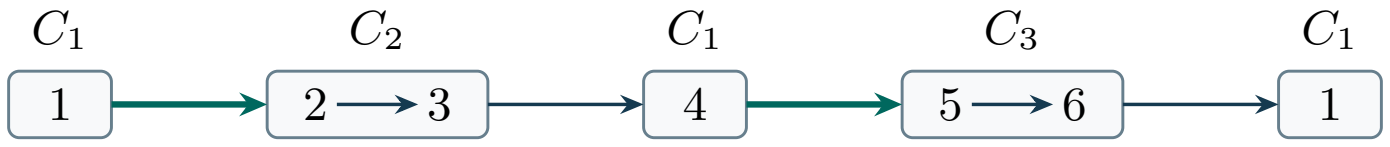
\begin{figure}[!htb]
\centering
\begin{tikzpicture}[x=1cm,y=1cm,font=\small,
  block/.style={draw=deep!65,fill=deep!3,rounded corners=2pt,line width=.55pt},
  walkarc/.style={-{Stealth[length=4.4pt,width=3.6pt]},draw=deep,line width=.65pt},
  first/.style={-{Stealth[length=5.2pt,width=4.4pt]},draw=accent,line width=1.2pt}]
  \foreach \leftend/\rightend/\middle/\cycleno in
    {-.34/.34/0/1,1.37/2.83/2.1/2,3.86/4.54/4.2/1,5.57/7.03/6.3/3,8.06/8.74/8.4/1}{
    \draw[block] (\leftend,-.22) rectangle (\rightend,.22);
    \node at (\middle,.49) {$C_{\cycleno}$};
  }
  \foreach \point/\pos/\name in
    {a/0/1,b/1.69/2,c/2.51/3,d/4.2/4,e/5.89/5,f/6.71/6,g/8.4/1}
    \node[inner sep=1.5pt] (\point) at (\pos,0) {$\name$};
  \draw[walkarc] (b)--(c);
  \draw[walkarc] (e)--(f);
  \draw[first] (.34,0)--(1.37,0);
  \draw[walkarc] (2.83,0)--(3.86,0);
  \draw[first] (4.54,0)--(5.57,0);
  \draw[walkarc] (7.03,0)--(8.06,0);
\end{tikzpicture}
\caption{A reference tour on six cities, read from left to right starting at city~1, and a cycle cover $F$ with cycles $C_1$, $C_2$, $C_3$. Each box groups consecutive cities on the same cycle of $F$. The bold edges $(1,2)$ and $(4,5)$ are the first to reach $C_2$ and $C_3$, and are marked. The edge $(3,4)$ re-enters $C_1$ at city~4 rather than city~1, and is not marked. To link $C_1$ and $C_2$ through the marked edge $(1,2)$, the decoder may use $(1,2)$ and its reverse $(2,1)$.}
\label{fig:marked-edges}
\end{figure}

\begin{proof}
We first show that the cycles of $F$ can be connected by links that come from edges of $T$. Start at any city and follow $T$ in one of its two directions; in the directed model, follow its own direction. Each time $T$ moves from a city on one cycle of $F$ to a city on a cycle of $F$ that it has not visited before, mark this edge of $T$ (Figure~\ref{fig:marked-edges}). The tour may leave a cycle and later return to it at a different city, so a cycle can be visited several times, but only the first entry into each cycle is marked. Each marked edge connects a newly reached cycle to a cycle reached earlier, so the marked edges, viewed as links between cycles, form a spanning tree on the cycles of $F$. If $F$ has a single cycle, no edge is marked.

Each marked edge $e$ joins two different cycles of $F$, so $e\notin F$, that is, $e\in T\setminus F$. The decoder could link these two cycles by $e$ and its reverse $\bar e$ at cost $w_e$, so the link between the two cycles costs at most $w_e$. The marked edges thus form a spanning tree on the cycles whose links cost at most $\sum_{e\text{ marked}}w_e$. The decoder uses a minimum spanning tree, which costs no more, and all round-trip costs are positive, so the decoder's links cost at most $\sum_{e\in T\setminus F}w_e$. Shortcutting does not increase the cost, hence
\[
 c(H(F))\le c(F)+\sum_{e\in T\setminus F}(c_e+c_{\bar e}).
\]
Subtracting $c(T)$, the edges in both $F$ and $T$ cancel, and
\[
 c(H(F))-c(T)\le\sum_{e\in F\setminus T}c_e-\sum_{e\in T\setminus F}c_e+\sum_{e\in T\setminus F}(c_e+c_{\bar e})
 =\sum_{e\in F\setminus T}c_e+\sum_{e\in T\setminus F}c_{\bar e}=\Delta(F,T).
\]
\end{proof}

\subsection{Choosing cycle covers without knowing the reference}\label{sec:game}
By Lemma~\ref{lem:patching}, it would suffice to find a cycle cover $F$ with $\Delta(F,T)\le L_2(p,T)$. The decoder, however, does not know $T$, and different reference tours may call for different cycle covers. Figure~\ref{fig:game-triangle} shows the only two cycle covers of three cities in the directed model; both are tours. Give each of the six edges cost one and score $1/2$. Each edge contributes $2\cdot(1/2)^2=1/2$ to the loss, so $L_2(p,T)=3$ for either reference.

\begin{figure}[!htb]
\centering
\begin{tabular}{@{}c@{\hspace{1.1cm}}c@{}}
\begin{tikzpicture}[baseline=(current bounding box.center),x=1cm,y=1cm,
    city/.style={circle,draw=deep,fill=white,inner sep=1.6pt,font=\small},
    arc/.style={-{Stealth[length=4pt]},deep,line width=.7pt}]
  \foreach \xoffset/\coverid in {0/1,2.25/2}{
    \begin{scope}[xshift=\xoffset cm]
      \node[city] (A\coverid) at (0,1.12) {$1$};
      \node[city] (B\coverid) at (.72,0) {$2$};
      \node[city] (C\coverid) at (-.72,0) {$3$};
      \node at (0,-.49) {$F_{\coverid}$};
    \end{scope}
  }
  \foreach \fromCity/\toCity in {A1/B1,B1/C1,C1/A1,A2/C2,C2/B2,B2/A2}
    \draw[arc] (\fromCity)--(\toCity);
\end{tikzpicture}
&
{\small\begin{tabular}{lcc}
  & \multicolumn{2}{c}{Reference}\\
  Cycle cover & $F_1$ & $F_2$\\ \midrule
  $F_1$ & 0 & 6\\
  $F_2$ & 6 & 0\\ \midrule
  Each with probability $1/2$ & 3 & 3
\end{tabular}}
\end{tabular}
\caption{The two cycle covers of three cities in the directed model. Each entry of the table is $\Delta(F,T)$ for the cycle cover $F$ in its row and the reference $T$ in its column; the last row averages the two rows above. Both tours cost three.}
\label{fig:game-triangle}
\end{figure}

Choosing $F_1$ gives $\Delta=0$ against the reference $F_1$, but $\Delta=6$ against $F_2$: every edge of $F_1$ points the opposite way from an edge of $F_2$, so three edges of $F_1$ are charged one each, and the three edges of $F_2$ that $F_1$ misses are charged one each for their reverses. Thus each cycle cover alone exceeds the loss against one of the two references. A random choice does better: picking each cycle cover with probability $1/2$ gives expected $\Delta=3$ against either reference. To use such a random choice, the decoder joins the cycles of every cycle cover that has positive probability and returns the cheapest of the resulting tours, which costs at most the expected cost.

We therefore look for a probability distribution $\omega$ on $\mathcal{F}$ such that $\mathbb{E}_{F\sim\omega}[\Delta(F,T)]\le L_2(p,T)$ for every tour $T$. It is convenient to require this for every cycle cover $S$ in place of $T$, with $\Delta(F,S)$ and $L_2(p,S)$ defined by the same formulas and $y_e(S)=1$ if $e\in S$ and $0$ otherwise. Consider the zero-sum game in which the decoder picks a cycle cover $F$, an adversary picks a cycle cover $S$, and the decoder pays $\Delta(F,S)-L_2(p,S)$. We seek a random choice for the decoder whose expected payment is at most zero against every $S$. We let the adversary pick any cycle cover, not only a tour. The argument below lets the decoder answer a random choice of the adversary by copying it, which requires both players to choose from the same set. In addition, the adversary's best answer is then a cycle cover of maximum weight, which can be computed in polynomial time (Appendix~\ref{app:lp}), whereas finding a tour of maximum weight is NP-hard.

\begin{lemma}[A good random choice exists]\label{lem:minimax}
There is a probability distribution $\omega$ on $\mathcal{F}$ such that
\begin{equation}\label{eq:mixture}
 \mathbb{E}_{F\sim\omega}\bigl[\Delta(F,S)\bigr]\le L_2(p,S)\qquad\text{for every }S\in\mathcal{F} .
\end{equation}
\end{lemma}
\begin{proof}
Suppose first that the adversary announces a probability distribution on $\mathcal{F}$, and let $z_e$ be the probability that its cycle cover $S$ contains the edge $e$. Let the decoder draw $F$ independently from the same distribution. Then $e\in F\setminus S$ with probability $z_e(1-z_e)$, which costs $c_e$, and $e\in S\setminus F$ with the same probability, which costs $c_{\bar e}$. Hence
\[
 \mathbb{E}[\Delta(F,S)]=\sum_e w_e\,z_e(1-z_e).
\]
On the other side, $y_e(S)$ equals one with probability $z_e$, so the expected squared error of $p_e$ is
\[
 z_e(1-p_e)^2+(1-z_e)p_e^2=z_e(1-z_e)+(p_e-z_e)^2 .
\]
Multiplying by $w_e$ and summing gives $\mathbb{E}[L_2(p,S)]=\sum_e w_ez_e(1-z_e)+\sum_e w_e(p_e-z_e)^2$. The first sum equals $\mathbb{E}[\Delta(F,S)]$, so the decoder's expected payment is $-\sum_e w_e(p_e-z_e)^2\le0$.

So far the decoder chose after seeing the adversary's distribution, but it must choose first. The game is finite, so by the minimax theorem \citep{vonneumann} the smallest expected payment that the decoder can guarantee by choosing first equals the largest expected payment that the adversary can guarantee by choosing first. We have just shown that the latter is at most zero. Hence some distribution $\omega$ of the decoder has expected payment at most zero against every distribution of the adversary, and in particular against every single cycle cover $S$. This is~\eqref{eq:mixture}.
\end{proof}

\subsection{The decoder and the proof of Theorem~\ref{thm:upper}}\label{sec:algorithm}
Lemma~\ref{lem:minimax} shows that a suitable distribution exists. The decoder must also compute one, although there may be exponentially many cycle covers. The next lemma, proved in Appendix~\ref{app:lp}, shows that this can be done.

\begin{lemma}[Computing the distribution]\label{lem:compute}
In both models, a distribution $\omega$ satisfying~\eqref{eq:mixture} can be computed in polynomial time, as a list of at most $|E|+1$ cycle covers with their probabilities.
\end{lemma}

The decoder takes the costs and the heatmap and proceeds as follows.
\begin{enumerate}
\item Compute a distribution $\omega$ satisfying~\eqref{eq:mixture} with Lemma~\ref{lem:compute}.
\item For every cycle cover $F$ on the list, compute the tour $H(F)$.
\item Return the cheapest of these tours.
\end{enumerate}

\begin{proof}[Proof of Theorem~\ref{thm:upper}]
Let $H$ be the returned tour and $T$ any tour. Since $H$ is the cheapest tour on the list, it costs at most the expected cost of $H(F)$ for $F\sim\omega$. By Lemma~\ref{lem:patching} and~\eqref{eq:mixture} with $S=T$,
\[
 c(H)\le\mathbb{E}_{F\sim\omega}\bigl[c(H(F))\bigr]\le c(T)+\mathbb{E}_{F\sim\omega}\bigl[\Delta(F,T)\bigr]\le c(T)+L_2(p,T).
\]
The distribution $\omega$ is computed without reference to $T$, so the same tour $H$ satisfies the bound for every $T$. By Lemma~\ref{lem:compute} the decoder computes at most $|E|+1$ tours $H(F)$, each in $O(n^2)$ time, so it runs in polynomial time.
\end{proof}

Any post-processing that does not increase the cost, such as 2-opt moves or MCTS started from $H$, preserves the guarantee of Theorem~\ref{thm:upper}.

\paragraph{The idea behind Lemma~\ref{lem:compute}.}
The expected payment depends on $\omega$ only through the probabilities $x_e$ that $F$ contains $e$: $F$ and $S$ are independent, and for fixed $S$ the payment is linear in the zero-one indicator vector of $F$, and vice versa. It therefore suffices to find suitable probabilities $x_e$ and then to write them as a distribution over cycle covers. In the directed model, the possible vectors $(x_e)$ are exactly the $n\times n$ matrices with nonnegative entries, zero diagonal and all row and column sums one \citep{birkhoff}, and linear programming duality for the assignment problem turns~\eqref{eq:mixture} into a linear program with $O(n^2)$ variables and constraints. In the undirected model we access the possible vectors $(x_e)$ through an algorithm for cycle covers of maximum weight and solve the linear program with the ellipsoid method \citep{gls}.

\subsection{Why the squared loss}
The only property of the loss used in the proof of Lemma~\ref{lem:minimax} is that it pays for the expected charge $w_ez_e(1-z_e)$ incurred when the decoder copies the adversary. The next remark shows that, among losses with this property, the squared loss is the cheapest when every score equals the probability that the reference tour uses the edge.

\begin{remark}\label{rem:why-squared}
Fix an edge $e$ and its score $p_e$. Consider any charge $\varphi_1$ for label one and $\varphi_0$ for label zero such that, for every $z\in[0,1]$, a label that equals one with probability $z$ has expected charge at least the expected cost $w_ez(1-z)$ of disagreeing on $e$ when the decoder copies the adversary:
\[
 z\,\varphi_1+(1-z)\,\varphi_0\ \ge\ w_e\,z(1-z)\qquad\text{for all } z\in[0,1].
\]
The left side is an affine function of $z$ lying above the concave function $w_ez(1-z)$. Taking $z=p_e$ shows that the expected charge at $z=p_e$ is at least $w_ep_e(1-p_e)$. The squared loss attains exactly this value, since $p_e(1-p_e)^2+(1-p_e)p_e^2=p_e(1-p_e)$, and its expected charge $w_e[z(1-p_e)^2+(1-z)p_e^2]$ is the line tangent to $w_ez(1-z)$ at $z=p_e$. Hence, among all per-edge charges for which the copying argument goes through, the squared loss has the smallest expected charge whenever the score equals the probability that the edge is in the reference tour. This is an instance of the representation of proper scoring rules by tangent lines of concave functions \citep[Theorem~1]{gneiting}.
\end{remark}

\section{Why the bound is tight}\label{sec:lower}
This section explains the idea behind Theorem~\ref{thm:lower}; Appendix~\ref{app:lower} gives the full proof. As in Section~\ref{sec:overview}, every score is zero or one, and the pairs with score one form vertex-disjoint paths that together contain every city and lie on a single optimal tour $T^\ast$. The only errors against $T^\ast$ are the pairs of $T^\ast$ that join consecutive paths. Each has absolute and squared error one and, for symmetric costs, round-trip cost twice its cost, so both losses equal $2J$, where $J$ is the total cost of these pairs. Theorem~\ref{thm:upper} then allows a decoder to spend up to $3J$ on joining the paths. We construct instances, together with a number $D$, in which it is NP-hard to tell whether the paths can be joined at cost about $D$ or only at cost close to $3D$.

The lower bound of \citet{elias} derives its constant from the inapproximability of TSP. Our instances instead have almost perfect scores, and the whole difficulty lies in joining the predicted paths. For distinct cities $i$ and $j$ of our instances, the cost is $c_{ij}=d_{ij}+\tau$, where $d_{ij}$ is the shortest-walk distance between their locations in an auxiliary graph and $\tau>0$ is a small number that keeps all costs positive. These costs satisfy the triangle inequality. In this section and in Appendix~\ref{app:lower}, the word \emph{edge} always means an edge of the auxiliary graph, and pairs of cities are called \emph{pairs}.

\paragraph{A graph whose paths collect labels.}
The auxiliary graph is built around an undirected graph $G$ with two vertices $u$ and $v$, in which every edge costs one and every simple path from $u$ to $v$ has the same length $D$. Every edge of $G$ carries a label, and several edges may carry the same label. A $u$--$v$ path \emph{meets} a label if it uses an edge with that label.

\begin{figure}[!htb]
\centering
\begin{tikzpicture}[x=1cm,y=1cm,font=\small,
  site/.style={circle,fill=white,draw=black,inner sep=0pt,minimum size=4.6pt},
  thin/.style={draw=deep,line width=.7pt},
  heavy/.style={draw=black,line width=1.3pt},
  used/.style={draw=accent,line width=1.1pt}]
  \draw[thin] (0,0) -- (1.6,-1.6) -- (8.4,-1.6) -- (10,0);
  \draw[used] (0,0) -- (1.6,1.6) -- (8.4,1.6) -- (10,0);
  \draw[heavy] (0,0) -- (10,0);
  \foreach \x/\ya/\yb in {3/1.6/.55,7/-1.6/-.55}{
    \draw[heavy] (\x,\ya) to[bend left=40] (\x,\yb);
    \draw[heavy] (\x,\ya) to[bend right=40] (\x,\yb);
  }
  \draw[thin] (5,0) -- (3,.55);
  \draw[accent,line width=.65pt,double=white,double distance=1.5pt] (5,0) -- (7,-.55);
  \foreach \p in {(0,0),(10,0),(5,0),(3,1.6),(3,.55),(7,-1.6),(7,-.55)} \node[site] at \p {};
  \node[left=2pt] at (0,0) {$u$};
  \node[right=2pt] at (10,0) {$v$};
  \node[above=3pt] at (5,0) {$o_0$};
  \node[left=2pt] at (3,.55) {$o_1$};
  \node[right=2pt] at (7,-.55) {$o_2$};
  \node[left=6pt] at (3,1.08) {$Z_1$};
  \node[right=6pt] at (7,-1.08) {$Z_2$};
\end{tikzpicture}
\caption{Thin lines are edges of cost one, and thick lines are heavy paths. The graph $G$ has two routes from $u$ to $v$; label~1 lies on the upper route, and label~2 only on the lower one. Each cycle $Z_\sigma$ consists of two heavy paths between the middle of an edge with label~$\sigma$ and the vertex $o_\sigma$, and two more heavy paths join the hub $o_0$ to $u$ and to $v$. The colored edges join all heavy paths at cost $D+2$: the upper route, which meets label~1, and the edge from $o_0$ to $o_2$, used twice.}
\label{fig:overview}
\end{figure}
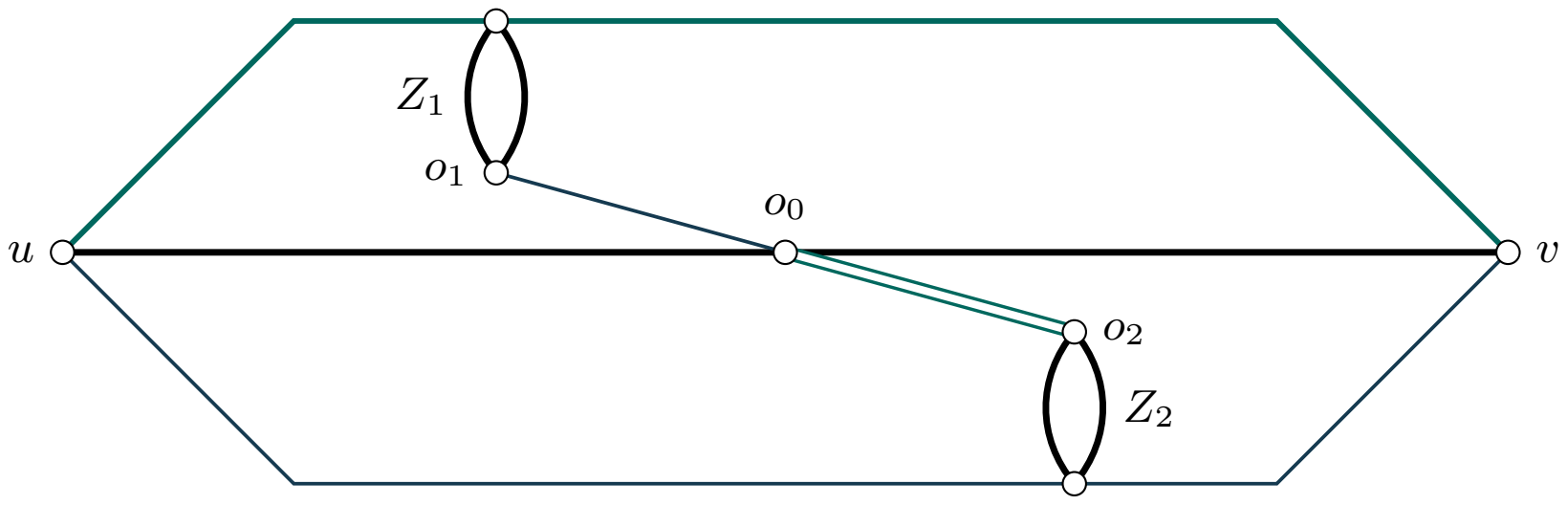

For each label $\sigma$ we add a cycle $Z_\sigma$ that passes through a point in the middle of every edge with label $\sigma$ and through one extra vertex $o_\sigma$. Consecutive vertices of $Z_\sigma$ are joined by a path of three expensive edges, which we call a \emph{heavy path}. Two more heavy paths lead from $v$ to a hub vertex $o_0$ and from $o_0$ to $u$, and $o_0$ is joined to every $o_\sigma$ by an edge of cost one (Figure~\ref{fig:overview}). We will place a city at every vertex of every heavy path and give score one exactly to the pairs of consecutive cities along heavy paths. The heavy paths then play the role of the predicted paths, and a tour joins them through edges of cost one.

\paragraph{Joining costs between $D$ and $3D$.}
Consider a closed walk that traverses every heavy path once and otherwise uses as few edges of cost one as possible; at the end of this section we explain why a cheapest tour behaves like such a walk. The heavy paths give two edges to every vertex on them, except $u$ and $v$, which get one edge each. A closed walk uses an even number of edges at every vertex, so its cost-one edges must contain a path from $u$ to $v$. The only cost-one edges outside $G$ join $o_0$ to the vertices $o_\sigma$, so this path lies in $G$ and contains a simple $u$--$v$ path of length $D$, which connects to the walk every cycle $Z_\sigma$ whose label it meets.

A cycle $Z_\sigma$ whose label the path misses must be reached by further edges of cost one. One way is to use the edge from $o_0$ to $o_\sigma$ twice, at cost two. The other way is to leave the path along edges of $G$ and come back, which closes cycles in $G$; this is cheaper than the hub only if those cycles meet new labels more often than once every two edges. Hence joining costs exactly $D$ if some $u$--$v$ path meets every label. Suppose instead that there are nearly $D$ labels, that every $u$--$v$ path misses almost all of them, and that cycles of $G$ meet new labels at most about once every two edges. Then joining costs nearly $D+2D=3D$. Lemma~\ref{lem:joining} in Appendix~\ref{app:lower} makes this precise.

\paragraph{Building such graphs.}
Such graphs come from three-dimensional matching. We are given three disjoint sets of the same size $k$ and a list of triples, each with one element from every set. It follows from the work of \citet{petrank} that, for some constant $\gamma>0$, it is NP-hard to tell whether some of the triples cover every element exactly once, or whether every collection of disjoint triples misses at least a fraction $\gamma$ of the elements, even when every element lies in at most three triples. We call instances of the first kind \emph{yes-instances} and instances of the second kind \emph{no-instances}. A first graph $G_1$ is a chain of blocks, one for every element of the first set. The block of the $i$th element lies between consecutive vertices $u_{i-1}$ and $u_i$, where $u_0=u$ and $u_k=v$, and consists of one path for every triple that contains this element; these paths have the same number of edges and no common internal vertices, and the last two edges of each path carry the other two elements of its triple as labels. A $u$--$v$ path thus chooses one triple for every element of the first set, and a perfect matching gives a $u$--$v$ path that meets every label. Two further steps make the no-instances behave as required. Labels shared by all paths of a block keep cycles from meeting new labels too often. A substitution adapted from \citet{couetoux}, which replaces every edge of $G_1$ by a copy of the graph built so far with suitably combined labels, then makes the fraction of labels that a $u$--$v$ path can meet in a no-instance arbitrarily small, while keeping the other properties (Lemma~\ref{lem:graph}). The graph $G$ is obtained from the result by subdividing every edge, so that the points where the cycles $Z_\sigma$ meet it become vertices (Appendix~\ref{app:cycles}).

\paragraph{From walks to tours.}
Expanding each move of an $n$-city tour $T$ into a shortest walk gives a closed walk of cost $c(T)-n\tau$. This walk visits both internal vertices of every heavy path. The edges of heavy paths are so expensive that a cheapest tour traverses every heavy path exactly once from end to end; its cost is then $n\tau$ plus the cost of the heavy paths plus the cost of joining them as above (Lemma~\ref{lem:tours}). In a yes-instance some optimal tour contains every pair with score one, and its loss is about $2D$. A decoder with the guarantee assumed in Theorem~\ref{thm:lower}, for some $\alpha<1$, would therefore return, in yes-instances, a tour whose expected joining cost is at most about $(1+2\alpha)D$, a constant fraction of $D$ below the nearly $3D$ that every tour pays in no-instances. Comparing the cost of the returned tour with a threshold between the two would decide the NP-hard problem.

\section{Conclusion}\label{sec:conclusion}
The round-trip squared loss measures the errors of a heatmap in units of travel cost. It bounds the excess cost of a polynomial-time decoder for symmetric and asymmetric metric costs alike, the constant one in front of it cannot be lowered, and for asymmetric costs the trip back cannot be left out of the charge. As a training objective, it bounds the expected excess cost of decoding and is minimized when every score equals the frequency with which the reference tours use the edge.

\FloatBarrier
\paragraph{Use of generative AI.}
The author used Claude Opus 5.5 (Anthropic) to assist with writing this paper. The author takes full responsibility for its content.

\FloatBarrier

\appendix
\section{Computing the decoder's distribution in polynomial time}\label{app:lp}
This appendix proves Lemma~\ref{lem:compute}.

\paragraph{From distributions to edge probabilities.}
There may be exponentially many cycle covers, but the expected payment depends only on edge probabilities. For $F\in\mathcal{F}$ let $\chi^F\in\{0,1\}^E$ be its indicator vector, and let $\mathcal{P}$ be the convex hull of these vectors. A distribution $\omega$ on $\mathcal{F}$ has the vector $x=\sum_F\omega_F\chi^F\in\mathcal{P}$, whose entry $x_e$ is the probability that $F$ contains $e$. Let the adversary's cycle cover $S$ be drawn independently, and let $z_e$ be the probability that $S$ contains $e$; for a single cycle cover, $z=\chi^S$. Then $e\in F\setminus S$ with probability $x_e(1-z_e)$, which is charged $c_e$, and $e\in S\setminus F$ with probability $(1-x_e)z_e$, which is charged $c_{\bar e}$. The expected squared error of $p_e$ is $z_e(1-p_e)^2+(1-z_e)p_e^2=p_e^2+(1-2p_e)z_e$. The expected payment of the decoder is therefore
\[
 \sum_e\Bigl[c_ex_e(1-z_e)+c_{\bar e}(1-x_e)z_e-w_e\bigl(p_e^2+(1-2p_e)z_e\bigr)\Bigr].
\]
Collecting the terms that contain $z_e$ and using $c_{\bar e}-w_e=-c_e$, we can write it as
\begin{equation}\label{eq:payment}
 \Psi(x,z)=\psi(x)+\sum_e g_e(x)\,z_e,\qquad
 \psi(x)=\sum_e c_ex_e-\sum_e w_ep_e^2,\qquad
 g_e(x)=2w_ep_e-c_e-w_ex_e .
\end{equation}
Hence $\omega$ satisfies~\eqref{eq:mixture} exactly when its vector $x$ satisfies $\Psi(x,\chi^S)\le0$ for every $S\in\mathcal{F}$. For fixed $x$, the most demanding $S$ is a cycle cover of maximum total weight when edge $e$ has weight $g_e(x)$. These weights, which may be negative, only select the adversary's answer; the costs used to build tours do not change. By Lemma~\ref{lem:minimax}, the set
\[
 \mathcal X=\bigl\{x\in\mathcal{P}:\ \Psi(x,\chi^S)\le0\ \text{for every } S\in\mathcal{F}\bigr\}
\]
is nonempty. It is a polyhedron, since each condition is linear in $x$. It remains to find a point of $\mathcal X$ and to write it as a combination of few cycle covers.

\paragraph{The directed model.}
Represent every city $i$ once as a departure and once as an arrival. A cycle cover is then a perfect matching between departures and arrivals that never matches a city to itself, so every $x\in\mathcal{P}$ is a nonnegative matrix with zero diagonal and all row and column sums one. Conversely, every such matrix lies in $\mathcal{P}$. To see this, consider a nonnegative matrix with zero diagonal whose rows and columns all have the same sum $r>0$. The entries of any set of rows sum to $r$ times the number of rows, and every column sums to $r$, so at least that many columns contain a positive entry in these rows. By Hall's theorem \citep{hall}, the positive entries contain a perfect matching, which avoids the diagonal because the diagonal is zero. Starting from $x$, where $r=1$, subtract the smallest entry on this matching from every entry on it, and record that amount as the weight of the matching. Every row and column loses the same amount, so the remaining matrix again has equal row and column sums, and while this common sum is positive the argument repeats. Each step makes at least one entry zero, so after at most $n(n-1)$ steps the remaining matrix is zero, and the recorded matchings, with their weights, form a distribution whose vector is $x$. This is the decomposition of \citet{birkhoff}.

To find a point of $\mathcal X$, note that $\max_{S\in\mathcal{F}}\sum_{e\in S}g_e(x)$ is the maximum weight of a perfect matching between departures and arrivals that avoids the diagonal. Give the departures and arrivals unrestricted real numbers $\mu_i$ and $\mu'_j$. If $\mu_i+\mu'_j\ge g_{ij}(x)$ for all $i\ne j$, where $g_{ij}(x)$ is the weight of the edge $(i,j)$, then every such matching has weight at most $\sum_i\mu_i+\sum_j\mu'_j$, and by linear programming duality for the assignment problem the smallest such bound equals the maximum weight \citep{schrijver}. Writing $c_{ij}$, $w_{ij}$ and $p_{ij}$ for the values that belong to the edge $(i,j)$, a point of $\mathcal X$, together with $\mu$ and $\mu'$, is a solution of the linear system
\[
 \begin{gathered}
 x_{ij}\ge0\ \ (i\ne j),\qquad \sum_{j\ne i}x_{ij}=1\ \ (i\in V),\qquad \sum_{i\ne j}x_{ij}=1\ \ (j\in V),\\
 \mu_i+\mu'_j\ge 2w_{ij}p_{ij}-c_{ij}-w_{ij}x_{ij}\ \ (i\ne j),\qquad
 \psi(x)+\sum_i \mu_i+\sum_j \mu'_j\le0 .
 \end{gathered}
\]
The system is linear in $x,\mu,\mu'$, it is feasible because $\mathcal X$ is nonempty, and it has $O(n^2)$ variables and constraints. Linear programs with rational data can be solved in polynomial time \citep{gls}, and the decomposition above uses at most $n(n-1)=|E|$ cycle covers. This proves Lemma~\ref{lem:compute} in the directed model.

\paragraph{The undirected model.}
We use no explicit description of $\mathcal{P}$, only one subroutine: given arbitrary rational edge weights, find a cycle cover of maximum weight. In the undirected model this is a weighted $b$-matching problem with degree two at every city and capacity one on every edge, and it can be solved in polynomial time \citep{edmonds}; see \citet[Chapters~30 and~33]{schrijver}. We use the subroutine twice.

First, to find a point of $\mathcal X$. By the polynomial-time equivalence of optimization and separation \citep[Chapter~6]{gls}, the subroutine yields a polynomial-time procedure that, given a rational vector, either confirms that it lies in $\mathcal{P}$ or returns a linear inequality that holds on $\mathcal{P}$ and fails at the vector. For a vector $x\in\mathcal{P}$, a cycle cover $S$ of maximum weight for the weights $g_e(x)$ either has $\Psi(x,\chi^S)>0$, which is a violated inequality of $\mathcal X$, or shows that $x\in\mathcal X$. With these two procedures, the ellipsoid method finds a rational point of $\mathcal X$ in polynomial time \citep[Chapter~6]{gls}.

Second, to write $x$ as a distribution, we use the algorithmic version of Carath\'eodory's theorem \citep[Theorem~6.5.11]{gls}: with the same subroutine, it expresses $x$ in polynomial time as a convex combination of at most $|E|+1$ indicator vectors of cycle covers. This proves Lemma~\ref{lem:compute} in the undirected model.

\FloatBarrier
\section{Proof of Theorem~\ref{thm:lower}}\label{app:lower}
Section~\ref{sec:lower} compares the cost of joining heavy paths in yes- and no-instances. As there, an \emph{edge} is an edge of an auxiliary graph, and pairs of cities are called \emph{pairs}. Two further facts turn this into a gap for tours. In a yes-instance, the cheap way of joining extends to an optimal tour that contains every pair with score one. In a no-instance, every tour pays the full cost of joining. Section~\ref{app:start} recalls the hardness of three-dimensional matching, and Lemma~\ref{lem:graph} turns it into a labeled graph (Sections~\ref{app:base} and~\ref{app:amplify}). Section~\ref{app:cycles} attaches the cycles and heavy paths, Lemma~\ref{lem:joining} bounds the cost of joining them, Lemma~\ref{lem:tours} relates this cost to tours and to the loss, and Section~\ref{app:conclude} completes the proof.

\subsection{The starting gap in three-dimensional matching}\label{app:start}
An instance consists of disjoint finite sets $X_1,X_2,X_3$ and a set $\mathcal{R}\subseteq X_1\times X_2\times X_3$ of triples. A matching is a set of triples, no two of which share an element. \citet{petrank} considers instances in which every element lies in a bounded number of triples, and scores an arbitrary set of triples by the number of elements that lie in exactly one of its triples. For the bound three, his Theorem~4.4 gives a constant $\gamma>0$ such that it is NP-hard to distinguish instances in which some set of triples scores $|X_1|+|X_2|+|X_3|$ from instances in which every set of triples scores at most $(1-\gamma)(|X_1|+|X_2|+|X_3|)$. We may decrease $\gamma$ to a positive rational number.

A set of triples with full score is a perfect matching. In a yes-instance we therefore have $|X_1|=|X_2|=|X_3|$, and every element lies in at least one triple; an instance that violates either condition is a no-instance, and our procedure rejects it at once. We may thus assume $|X_1|=|X_2|=|X_3|=k\ge1$ and that every element lies in one to three triples. Each triple of a matching adds three to the score, so in a no-instance every matching has at most $(1-\gamma)k$ triples. This consequence is all we use.

From such an instance we construct a graph whose $u$--$v$ paths choose sets of triples. Its edges carry labels, and several edges may carry the same label. A path or cycle \emph{meets} a label if it uses an edge with that label. For a graph $G'$ we write $|G'|$ for its number of edges.

\begin{lemma}[A labeled graph]\label{lem:graph}
Fix integers $s\ge3$ and $t\ge1$, and put $\lambda=1/2+1/s$ and $\beta_t=(1+t\gamma/s)^{-1}$. From an instance as above one can compute in polynomial time a graph $G_t$ with two vertices $u$ and $v$, whose edges carry $M_t$ different labels, such that the following hold.
\begin{enumerate}
\item[(a)] Every simple $u$--$v$ path of $G_t$ has exactly $M_t$ edges, and $|G_t|\le3^tM_t$.
\item[(b)] Every simple cycle of $G_t$ with $\kappa$ edges meets at most $\lambda\kappa$ different labels.
\item[(c)] In a yes-instance, some simple $u$--$v$ path of $G_t$ meets all $M_t$ labels.
\item[(d)] In a no-instance, every simple $u$--$v$ path of $G_t$ meets at most $\beta_tM_t$ labels.
\end{enumerate}
\end{lemma}

Section~\ref{app:base} constructs $G_1$, and Section~\ref{app:amplify} constructs $G_t$ from it and completes the proof.

\subsection{A graph in which a \texorpdfstring{$u$--$v$}{u-v} path selects one triple per element}\label{app:base}
\begin{figure}[!htb]
\centering
\begin{tikzpicture}[x=1cm,y=1cm,font=\small,
  junction/.style={circle,fill=black,inner sep=0pt,minimum size=4.5pt},
  point/.style={circle,fill=black,inner sep=0pt,minimum size=3.6pt},
  arm/.style={line width=.7pt}]
  \node[junction] (A) at (0,0) {};
  \node[junction] (B) at (4.7,0) {};
  \node[junction] (C) at (9.4,0) {};
  \foreach \p/\x/\y in {a/1.15/.8,b/3.55/.8,c/1.15/-.8,d/3.55/-.8,
                           e/5.85/.8,f/8.25/.8,g/5.85/-.8,h/8.25/-.8}
    \node[point] (\p) at (\x,\y) {};
  \foreach \source/\target/\value in {A/a/\pi_1,a/b/a_1,b/B/a'_1,
                                         B/e/\pi_2,e/f/a_2,f/C/a'_2}
    \draw[arm,accent] (\source) -- node[above=2pt,text=black] {$\value$} (\target);
  \foreach \source/\target/\value in {A/c/\pi_1,c/d/a_2,d/B/a'_2,
                                         B/g/\pi_2,g/h/a_1,h/C/a'_1}
    \draw[arm] (\source) -- node[below=2pt,text=black] {$\value$} (\target);
  \node[left=2pt] at (A) {$u_0$};
  \node[below=5pt] at (B) {$u_1$};
  \node[right=2pt] at (C) {$u_2$};
\end{tikzpicture}
\caption{Two blocks of $G_1$ with $s=3$, for the triples $(1,a_1,a'_1)$, $(1,a_2,a'_2)$, $(2,a_2,a'_2)$ and $(2,a_1,a'_1)$. The first edge of every path in block $i$ carries the padding label $\pi_i$. Taking both upper paths (colored) meets all six labels. Going out on one path of a block and back on the other takes six edges but meets only five different labels.}
\label{fig:base}
\end{figure}
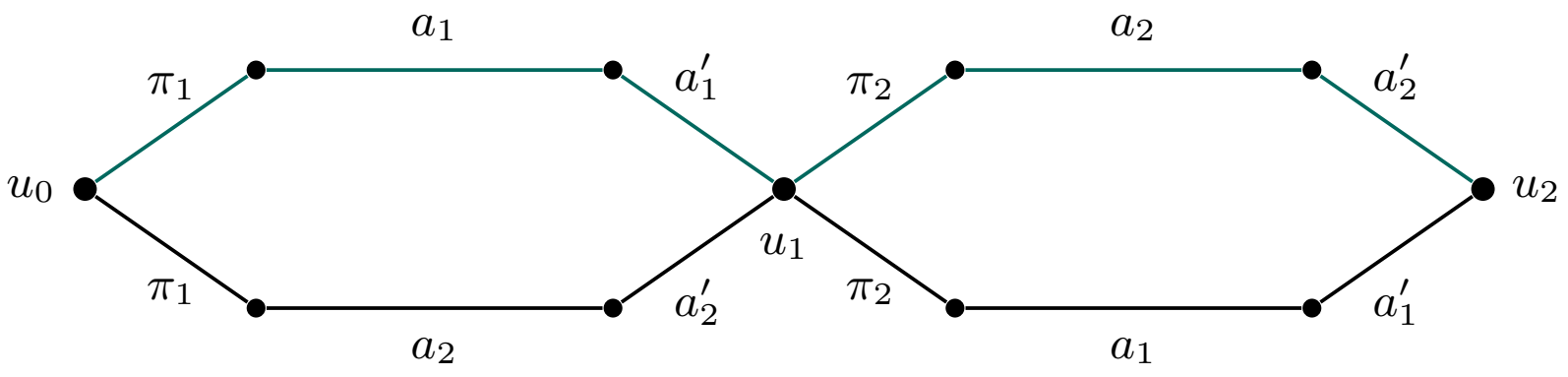

Write $X_1=\{1,\ldots,k\}$, and let $s\ge3$ be the integer of Lemma~\ref{lem:graph}. The graph $G_1$ has vertices $u=u_0,u_1,\ldots,u_k=v$. For every triple $(i,a,a')\in\mathcal{R}$ it has a path of $s$ edges from $u_{i-1}$ to $u_i$ with its own internal vertices; we call the paths between $u_{i-1}$ and $u_i$ \emph{block}~$i$. The last two edges of this path carry the labels $a\in X_2$ and $a'\in X_3$. Its first $s-2$ edges carry the padding labels $\pi_{i,1},\ldots,\pi_{i,s-2}$, which are the same on every path of block~$i$ and occur in no other block. Figure~\ref{fig:base} shows two blocks.

A simple path from $u$ to $v$ passes through $u_0,u_1,\ldots,u_k$ in this order and uses exactly one path of every block. These paths have length $M_1=ks$. There are also exactly $M_1$ different labels, namely $k(s-2)$ padding labels and the $2k$ elements of $X_2\cup X_3$. Each label lies on at most three edges, because every element of $X_2\cup X_3$ lies in at most three triples and every block has at most three paths. In a yes-instance, the $u$--$v$ path that takes the paths of a perfect matching meets all $M_1$ labels.

In a no-instance, suppose a $u$--$v$ path misses $\delta_2$ elements of $X_2$ and $\delta_3$ elements of $X_3$. Its $k$ triples contain $k-\delta_2$ different elements of $X_2$; keeping one triple for each of them discards $\delta_2$ triples. Doing the same for $X_3$ among the remaining triples discards at most $\delta_3$ more. The triples that remain have pairwise different elements in $X_1$, $X_2$ and $X_3$, so they form a matching, and $k-\delta_2-\delta_3\le(1-\gamma)k$. Hence every $u$--$v$ path misses at least $\gamma k$ labels.

Every simple cycle of $G_1$ lies within one block, because each $u_i$ separates the earlier blocks from the later ones, and it consists of two paths of that block. These paths share their $s-2$ padding labels, so the cycle has $2s$ edges and at most $s+2$ different labels. Hence every simple cycle of $G_1$ with $\kappa$ edges meets at most $\frac{s+2}{2s}\kappa=\lambda\kappa$ different labels. Taking $s$ large makes cycles meet about one label per two edges. However, every $u$--$v$ path meets all padding labels, a fraction $(s-2)/s$ of all labels, even in a no-instance. The next step makes the fraction of labels met by a $u$--$v$ path in a no-instance arbitrarily small, while keeping the bound $\lambda$ for cycles.

\subsection{Amplifying the number of missed labels}\label{app:amplify}
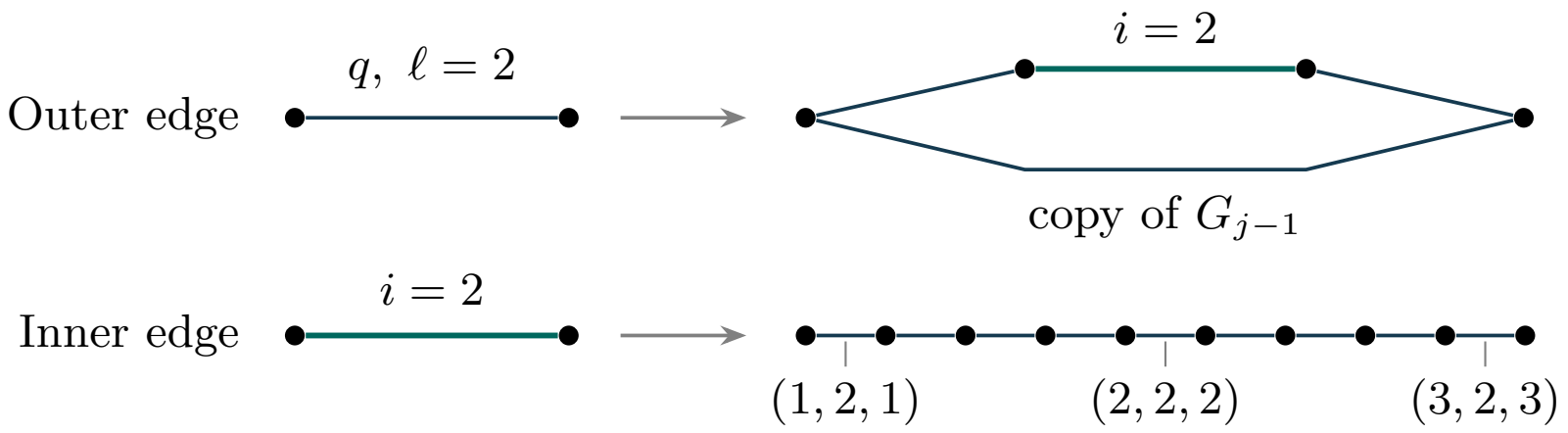
\begin{figure}[!htb]
\centering
\begin{tikzpicture}[x=1cm,y=1cm,font=\small,
  point/.style={circle,fill=black,inner sep=0pt,minimum size=3.8pt},
  atom/.style={draw=deep,line width=.7pt},
  change/.style={-{Stealth[length=5pt]},gray,line width=.7pt}]
  \node[anchor=east] at (0,1.55) {Outer edge};
  \node[point] (a) at (.25,1.55) {};
  \node[point] (b) at (2.1,1.55) {};
  \draw[atom] (a)--node[above=2pt] {$q,\ \ell=2$} (b);
  \draw[change] (2.45,1.55)--(3.3,1.55);
  \node[point] (s) at (3.7,1.55) {};
  \node[point] (t) at (8.55,1.55) {};
  \node[point] (p) at (5.18,1.88) {};
  \node[point] (q) at (7.08,1.88) {};
  \draw[atom] (s)--(p);
  \draw[atom,accent,line width=1.1pt] (p)--node[above=1pt,text=black] {$i=2$} (q);
  \draw[atom] (q)--(t);
  \draw[deep,line width=.7pt] (s)--(5.18,1.20)--(7.08,1.20)--(t);
  \node[below=1pt] at (6.13,1.18) {copy of $G_{j-1}$};
  \node[anchor=east] at (0,.08) {Inner edge};
  \node[point] (c) at (.25,.08) {};
  \node[point] (d) at (2.1,.08) {};
  \draw[atom,accent,line width=1.1pt] (c)--node[above=2pt,text=black] {$i=2$} (d);
  \draw[change] (2.45,.08)--(3.30,.08);
  \foreach \k in {0,...,9} \node[point] (n\k) at ({3.7+.54*\k},.08) {};
  \foreach \k [evaluate=\k as \next using int(\k+1)] in {0,...,8}
    \draw[atom] (n\k)--(n\next);
  \foreach \k/\value in {0/{(1,2,1)},4/{(2,2,2)},8/{(3,2,3)}}{
    \draw[gray] ({3.97+.54*\k},.04)--({3.97+.54*\k},-.13);
    \node[below,inner sep=2pt] at ({3.97+.54*\k},-.13) {$\value$};
  }
\end{tikzpicture}
\caption{An outer edge at occurrence $\ell=2$ of the outer label $q$ is replaced by a copy of $G_{j-1}$ between the same endpoints. For $M=3$, the highlighted inner edge with label $i=2$ becomes a path of nine edges, which carry the labels $(q,\nu)$ with $\nu_2=2$. The vectors $\nu$ of the first, fifth and ninth edges are shown below them.}
\label{fig:substitution}
\end{figure}

\paragraph{The substitution.}
For $j\ge1$ write $M_j$ for the number of labels of $G_j$. For a positive integer $M$ write $[M]=\{1,\ldots,M\}$. To form $G_j$ for $j\ge2$, let $M=M_{j-1}$ and number the labels of $G_{j-1}$ by $[M]$. Take $G_1$, the outer graph, and replace each of its edges by a new copy of $G_{j-1}$, an inner graph, identifying the vertices $u$ and $v$ of the copy with the two endpoints of the edge. We call the labels of $G_1$ \emph{outer labels} and the labels of $G_{j-1}$ \emph{inner labels}. Each label $q$ of $G_1$ lies on at most three edges; number these occurrences $1,2,3$ in a fixed order. In the copy that replaces occurrence $\ell$ of $q$, replace every edge with inner label $i\in[M]$ by a path of $M^2$ new edges that carry, one each, the labels $(q,\nu)$ with $\nu\in[M]^3$ and $\nu_\ell=i$, in lexicographic order (Figure~\ref{fig:substitution}).

\paragraph{Why the substitution helps.}
Suppose a $u$--$v$ path uses occurrences one and two of the same outer label $q$, and inside each of the two inner graphs it meets half of the inner labels. At occurrence one it meets the labels $(q,\nu)$ whose first coordinate $\nu_1$ is among the inner labels it meets there, and at occurrence two those whose second coordinate $\nu_2$ is among the inner labels it meets there. Figure~\ref{fig:overlap} shows the result: both visits meet the labels in the top-left cell and neither meets those in the bottom-right cell, so together the two visits meet three quarters of the labels $(q,\nu)$, although each alone meets half. In a no-instance, the vertices of $G_1$ that a $u$--$v$ path visits form a $u$--$v$ path of $G_1$, which misses some outer labels; since it has as many edges as there are outer labels, it must use other outer labels more than once. Repeated visits to one outer label thus meet fewer new labels than the same number of visits to different outer labels, although they use the same number of edges. The computation at the end of this subsection turns this observation into a bound.

\begin{figure}[!htb]
\centering
\begin{tikzpicture}[x=2.15cm,y=.55cm,font=\small]
  \fill[accent!23] (0,1) rectangle (1,2);
  \fill[accent!9] (0,0) rectangle (1,1);
  \fill[accent!9] (1,1) rectangle (2,2);
  \draw[deep] (0,0) rectangle (2,2) (1,0)--(1,2) (0,1)--(2,1);
  \node at (.5,1.5) {Both visits};
  \node at (1.5,1.5) {Second only};
  \node at (.5,.5) {First only};
  \node at (1.5,.5) {Missed};
  \node[above] at (.5,2) {$1,2$};
  \node[above] at (1.5,2) {$3,4$};
  \node[above] at (1,2.85) {First coordinate of $\nu$};
  \node[left] at (0,1.5) {$1,2$};
  \node[left] at (0,.5) {$3,4$};
  \node[anchor=east] at (-.31,1) {Second coordinate of $\nu$};
\end{tikzpicture}
\caption{Fix an outer label $q$ and the third coordinate of $\nu$, and let each coordinate take the values $1,2,3,4$. In the inner graph at occurrence one the path meets the inner labels $1,2$, so it meets the labels $(q,\nu)$ with $\nu_1\in\{1,2\}$, the left column. At occurrence two it again meets the inner labels $1,2$, which gives $\nu_2\in\{1,2\}$, the top row. The four cells have equal size for every value of the third coordinate.}
\label{fig:overlap}
\end{figure}

\paragraph{Counting labels and edges.}
Every label $(q,\nu)$ occurs: take any occurrence $\ell$ of $q$; by induction the copy at that occurrence has an edge with inner label $\nu_\ell$, and the path replacing it carries $(q,\nu)$. There are $M_1$ outer labels $q$ and $M^3$ vectors $\nu$ for each of them, and each of the $|G_1|$ inner graphs contributes $|G_{j-1}|\,M^2$ edges. Since $G_1$ has at most $3k$ paths of $s$ edges, $|G_1|\le3ks=3M_1$, and by induction $|G_{j-1}|\le3^{j-1}M$. Hence
\[
 M_j=M_1M^3=(ks)^{(3^j-1)/2}
 \qquad\text{and}\qquad
 |G_j|=|G_1|\,|G_{j-1}|\,M^2\le3^jM_j .
\]

\paragraph{Paths and cycles of $G_j$.}
An inner graph meets the rest of $G_j$ only at its two ends. A simple $u$--$v$ path of $G_j$ that enters an inner graph must leave it at the other end, since leaving at the entry would repeat that vertex. Listing the vertices of $G_1$ that the path visits gives a simple $u$--$v$ path of $G_1$, which we call its \emph{outer path}. Inside every inner graph it passes through, the internal vertices of each path of $M^2$ edges have two neighbors, so the path runs through whole such paths; replacing each of them by the inner edge it came from gives a simple $u$--$v$ path of $G_{j-1}$. By induction that path has $M$ edges, so every simple $u$--$v$ path of $G_j$ has $M_1\cdot M\cdot M^2=M_j$ edges.

A simple cycle of $G_j$ either passes through several inner graphs or stays within one. In the first case it crosses each inner graph it enters from one end to the other, so the vertices of $G_1$ on it form a simple cycle of $G_1$. If this cycle has $\kappa$ edges, it meets at most $\lambda\kappa$ outer labels. The cycle of $G_j$ has $\kappa M^3$ edges, in whichever direction it crosses the inner graphs, and it meets only labels $(q,\nu)$ whose outer label $q$ lies on this cycle of $G_1$, at most $\lambda\kappa M^3$ of them. In the second case, the internal vertices of each path of $M^2$ edges have two neighbors, so the cycle runs through whole such paths, and replacing each path by the inner edge it came from gives a simple cycle of $G_{j-1}$. By induction, if that cycle has $\kappa$ edges, it meets at most $\lambda\kappa$ inner labels. In one inner graph, inner edges with the same label $i$ become paths with the same $M^2$ labels, those with $\nu_\ell=i$, and different inner labels give disjoint sets of labels. The cycle of $G_j$ therefore has $\kappa M^2$ edges and at most $\lambda\kappa M^2$ labels. In both cases, every simple cycle of $G_j$ with $\kappa$ edges meets at most $\lambda\kappa$ different labels.

\paragraph{How many labels can a \texorpdfstring{$u$--$v$}{u-v} path meet?}
In a yes-instance, take a $u$--$v$ path of $G_1$ that meets every outer label and, inside every inner graph it uses, a $u$--$v$ path that meets every inner label, which exists by induction. At a used occurrence $\ell$ of $q$, the inner path meets every value of the coordinate $\nu_\ell$, so the paths of $M^2$ edges it traverses carry every label $(q,\nu)$. Hence some $u$--$v$ path of $G_j$ meets all $M_j$ labels.

In a no-instance, let $f_j$ be the largest fraction of the $M_j$ labels that a simple $u$--$v$ path of $G_j$ can meet; Section~\ref{app:base} gives $f_1\le1-\gamma k/(ks)=1-\gamma/s$. Fix a simple $u$--$v$ path of $G_j$ and put $f=f_{j-1}$. Suppose its outer path uses $b_q\ge1$ edges with the outer label $q$; they are different occurrences of $q$. Inside the copy at occurrence $\ell$, the path meets a set $K_\ell\subseteq[M]$ of inner labels with $|K_\ell|\le fM$. It misses the label $(q,\nu)$ exactly when $\nu_\ell\notin K_\ell$ for every used occurrence $\ell$. The used occurrences are different coordinates of $\nu$, so the fraction of vectors $\nu\in[M]^3$ for which $(q,\nu)$ is missed equals $\prod_\ell(1-|K_\ell|/M)\ge(1-f)^{b_q}$. The fraction of labels $(q,\nu)$ that the path meets is therefore at most
\[
 1-(1-f)^{b_q}=\sum_{i=0}^{b_q-1}f(1-f)^i
           \le f+(b_q-1)f(1-f)
           =b_qf-(b_q-1)f^2 ,
\]
where the inequality bounds every term with $i\ge1$ by $f(1-f)$. Outer labels that the outer path does not use contribute nothing. Over the used outer labels, $\sum_q b_q=M_1$, the length of the outer path. The outer path meets at most $M_1-\gamma k$ outer labels by Section~\ref{app:base}, so $\sum_q(b_q-1)\ge\gamma k$. Averaging the last bound over all $M_1=ks$ outer labels gives
\[
 f_j\le f-\frac{\gamma}{s}f^2=f\Bigl(1-\frac{\gamma f}{s}\Bigr).
\]
If $f_j=0$ for some $j$, then all later values vanish. Otherwise $1/(1-x)\ge1+x$ for $0\le x<1$ gives $1/f_j\ge1/f_{j-1}+\gamma/s$, and $1/f_1\ge1+\gamma/s$. Hence $1/f_t\ge1+t\gamma/s$: in a no-instance, every simple $u$--$v$ path of $G_t$ meets at most a fraction $\beta_t$ of the labels. For fixed $s$, increasing $t$ sends this bound to zero, while simple cycles still meet at most $\lambda\kappa$ labels when they have $\kappa$ edges.

This proves properties (a)--(d) of Lemma~\ref{lem:graph}. For fixed $s$ and $t$, the graph $G_t$ has at most $3^tM_t=3^t(ks)^{(3^t-1)/2}$ edges, a polynomial in $k$, and it can be constructed in polynomial time.

\subsection{Cycles for labels, heavy paths, and cities}\label{app:cycles}
Labels so far describe a property of a single path, and a tour could simply ignore a missed label. To give every label a cost, we attach to each label a cycle that every tour must visit and that offers a fallback connection.

\paragraph{Vertex labels.}
Fix $t$. Subdivide every edge of $G_t$ into $r+1$ edges of cost one, where $r\ge1$ is an integer. If the edge has label $i$, give its $r$ new vertices the labels $(i,1),\ldots,(i,r)$; we call these \emph{vertex labels}. Call the subdivided graph $G$ and write
\[
 D=(r+1)M_t,\qquad m=rM_t,\qquad \theta=\frac mD=\frac r{r+1}.
\]
By Lemma~\ref{lem:graph}, every simple $u$--$v$ path of $G$ has $D$ edges, and there are $m$ vertex labels. A simple cycle of $G$ with $\kappa$ edges comes from a simple cycle of $G_t$ with $\kappa/(r+1)$ edges, which meets at most $\lambda\kappa/(r+1)$ labels, so the cycle meets at most $\lambda\theta\kappa$ vertex labels. In a yes-instance some $u$--$v$ path meets all $m$ vertex labels; in a no-instance every $u$--$v$ path meets at most $\beta_tm$ of them. In the outline of Section~\ref{sec:lower}, every labeled edge carried a single point in its middle. Here every edge of $G_t$ is split into $r+1$ edges of cost one, whose $r$ new vertices carry $r$ different labels, so that the number $m=\theta D$ of labels is close to the length $D$ of a $u$--$v$ path. The labels of Section~\ref{sec:lower} are these vertex labels.

\paragraph{Cycles and heavy paths.}
Number the vertex labels $1,\ldots,m$. For every $\sigma$ add a vertex $o_\sigma$, and form a cycle $Z_\sigma$ through all vertices of $G$ with label $\sigma$ and through $o_\sigma$, in a fixed cyclic order. Join consecutive vertices of $Z_\sigma$ by a \emph{heavy path}, a new path of three edges through two new vertices; even a cycle with only two vertices gets two heavy paths with different internal vertices. Add a hub vertex $o_0$, a heavy path from $v$ to $o_0$ and one from $o_0$ to $u$, and an edge from $o_0$ to every $o_\sigma$. Every edge of $G$ and every edge from $o_0$ to a vertex $o_\sigma$ with $\sigma\ge1$ costs one, and every edge of a heavy path costs an integer $W>D+2m$. Write $\Gamma$ for the resulting graph. The vertices $o_0,o_1,\ldots,o_m$ do not belong to $G$, and they are joined to $G$ only by heavy paths.

The cycles $Z_\sigma$ contain $r|G_t|$ vertices of $G$ and $m$ vertices $o_\sigma$, with one heavy path per vertex, so with the two heavy paths at the hub there are $h=r|G_t|+m+2$ heavy paths. Place four cities on every heavy path, one at each of its four vertices; two heavy paths that share an end vertex therefore place two different cities at that vertex. There are $n=4h$ cities. A pair of cities has score one if the two cities are consecutive on a heavy path, and score zero otherwise. In the directed model, the pairs with score one are oriented along the cyclic order of each $Z_\sigma$ and along $v\to o_0\to u$ at the hub. The pairs with score one form $h$ vertex-disjoint paths of three pairs each, which together contain every city.

\subsection{The cost of joining the heavy paths}\label{app:joining}
Take one copy of every edge of every heavy path. We say that a multiset $A$ of edges of cost one \emph{joins the heavy paths} if adding $A$ to these edges gives a connected multigraph in which every vertex has even degree. Let $U$ be the smallest size of such a multiset. Some multiset of size at most $D+2m$ always joins the heavy paths: take any $u$--$v$ path in $G$, and add the edge from $o_0$ to $o_\sigma$ twice for every $\sigma$ whose cycle the path does not meet. The path connects the cycles whose labels it meets, the doubled edges connect all other cycles, and the two heavy paths at the hub close the path.

\begin{lemma}[Cost of joining the heavy paths]\label{lem:joining}
In a yes-instance $U=D$. In a no-instance $U\ge D+2\rho D$, where
\[
 \rho=(1-\beta_t)\min\Bigl\{\theta,\frac1{2\lambda}\Bigr\}.
\]
\end{lemma}
\begin{proof}
Let $A$ join the heavy paths. In the edges of the heavy paths alone, $u$ and $v$ have degree one, every other vertex on a heavy path has degree two, and all remaining vertices have degree zero. Let $A_{\mathrm{odd}}$ contain one copy of every edge that $A$ uses an odd number of times. Since all degrees are even after adding $A$, the vertices of odd degree in $A_{\mathrm{odd}}$ are exactly $u$ and $v$. A vertex $o_\sigma$ with $\sigma\ge1$ has only one edge of cost one, the edge to $o_0$, so $A$ uses this edge an even number of times and it is not in $A_{\mathrm{odd}}$. Hence all edges of $A_{\mathrm{odd}}$ belong to $G$. The component of $A_{\mathrm{odd}}$ that contains $u$ has an even number of vertices of odd degree, so it also contains $v$. Remove from $A_{\mathrm{odd}}$ a simple $u$--$v$ path $Q$. All remaining degrees are even, so the remaining edges split into edge-disjoint simple cycles; let $\kappa$ be their total number of edges, with $\kappa=0$ if there are none. The path $Q$ is a simple $u$--$v$ path of $G$, so it has $D$ edges and $|A_{\mathrm{odd}}|=D+\kappa$. This proves $U\ge D$ for every instance. In a yes-instance, a $u$--$v$ path that meets every vertex label joins the heavy paths by itself, so $U=D$.

In a no-instance, $Q$ meets at most $\beta_tm$ vertex labels, and the cycles meet at most $\lambda\theta\kappa$ further vertex labels. Call $\sigma$ \emph{missed} if no vertex of $Z_\sigma$ lies on an edge of $A_{\mathrm{odd}}$. The number $m'$ of missed labels therefore satisfies $m'\ge[(1-\beta_t)m-\lambda\theta\kappa]_+$, where $[x]_+=\max\{x,0\}$.

It remains to show that every missed cycle costs two more edges of cost one. Let $\Gamma_{\mathrm{odd}}$ consist of the edges of all heavy paths, one copy of every edge of $A_{\mathrm{odd}}$, and every other vertex used by $A$ as an isolated vertex. In $\Gamma_{\mathrm{odd}}$, the path $Q$ and the two heavy paths at the hub lie in one component, which contains $u$, $v$ and $o_0$. Every missed cycle $Z_\sigma$ forms a component of its own: none of its vertices in $G$ lies on $A_{\mathrm{odd}}$, its edge to $o_0$ is not in $A_{\mathrm{odd}}$, and its heavy paths share no vertex with other cycles or with the hub. Hence $\Gamma_{\mathrm{odd}}$ has at least $m'+1$ components. Every edge of $A$ outside $A_{\mathrm{odd}}$ is used an even, positive number of times, and adding these edges to $\Gamma_{\mathrm{odd}}$ must give a connected graph. Contracting every component of $\Gamma_{\mathrm{odd}}$ to a single vertex shows that at least $m'$ different such edges join different components. Each of them is used at least twice, so $|A|\ge|A_{\mathrm{odd}}|+2m'$. This count holds even when such an edge joins two missed cycles or passes through vertices outside every cycle.

Put $m_0=(1-\beta_t)m$. Then $|A|-D\ge\kappa+2[m_0-\lambda\theta\kappa]_+$. As a function of $\kappa\ge0$, this lower bound is affine up to $\kappa=m_0/(\lambda\theta)$ and equals $\kappa$ afterwards. Its minimum is therefore the smaller of its values at $\kappa=0$ and $\kappa=m_0/(\lambda\theta)$:
\[
 \min\Bigl\{2m_0,\frac{m_0}{\lambda\theta}\Bigr\}
     =2(1-\beta_t)D\min\Bigl\{\theta,\frac1{2\lambda}\Bigr\}=2\rho D ,
\]
where we used $m=\theta D$.
\end{proof}

\subsection{Why every tour pays for joining}\label{app:tours}
\paragraph{Costs.}
Let $d_{ij}$ be the length of a shortest walk in $\Gamma$ between the vertices of cities $i$ and $j$. Two different cities may sit at the same vertex, so to make all costs positive we put $\tau=(h+1)^{-2}$, $c_{ii}=0$, and $c_{ij}=d_{ij}+\tau$ for $i\ne j$. The triangle inequality holds because it holds for $d$ and routing through a third city adds $\tau$ twice. The costs are symmetric, so the same matrix defines an instance of both models.

\begin{lemma}[Tours of the instance]\label{lem:tours}
Every tour costs at least $3hW+U+n\tau$, and some tour $T^\ast$ of exactly this cost contains every pair with score one, in the directed model with its orientation. Hence $\mathrm{OPT}=3hW+U+n\tau$, and
\[
 \min_{T\in\mathcal T^\star}L_2(p,T)=\min_{T\in\mathcal T^\star}L_1(p,T)=2(U+h\tau).
\]
\end{lemma}

The rest of this subsection proves the lemma.

\paragraph{Closed walks in $\Gamma$.}
Traversing all $h$ heavy paths once costs $3hW$. We claim that a cheapest closed walk in $\Gamma$ that visits every vertex carrying a city costs exactly $3hW+U$. Fix such a walk and a heavy path, and let $\xi_1,\xi_2,\xi_3$ be the numbers of times the walk uses its three edges. Each internal vertex of the heavy path has even degree in the walk, so $\xi_1+\xi_2$ and $\xi_2+\xi_3$ are even, and the three numbers have the same parity. If they are odd, their sum is at least three, with equality exactly when the walk traverses the heavy path once from end to end. If they are even, the walk uses at least two of the three edges, each at least twice: using only an end edge misses the farther internal vertex, and using only the middle edge leaves the two internal vertices disconnected from the rest of the walk. The heavy path then costs at least $4W$. Hence every heavy path costs at least $3W$, and any heavy path that is not traversed exactly once costs at least $W>D+2m\ge U$ more. If the walk traverses every heavy path exactly once, it uses every edge of every heavy path once, and its edges of cost one join the heavy paths, so there are at least $U$ of them. A walk that traverses every heavy path once and adds a smallest multiset that joins the heavy paths costs $3hW+U$. Every walk therefore costs at least $3hW+U$, and this value is attained.

\paragraph{A lower bound for every tour.}
Every tour pays exactly $n\tau$ in the increments $\tau$. Replacing each of its moves by a shortest walk in $\Gamma$ gives a closed walk that visits every vertex carrying a city, so every tour costs at least $3hW+U+n\tau$.

\paragraph{An optimal tour containing every pair with score one.}
Take a smallest multiset $A$ that joins the heavy paths. Its edges have odd degree exactly at $u$ and $v$, which therefore lie in the same component of $A$. Orient an Euler trail of that component from $u$ to $v$, and an Euler circuit of every other component. Orient each cycle $Z_\sigma$ along its cyclic order and the two heavy paths at the hub from $v$ through $o_0$ to $u$. The resulting directed multigraph is connected, and every vertex has as many incoming as outgoing edges, so it has a directed Euler circuit. The internal vertices of every heavy path have one incoming and one outgoing edge, so the circuit traverses each heavy path in one piece. Start the circuit at the beginning of a heavy path, and list the four cities of every heavy path when the circuit traverses it. Every city is listed exactly once. Moving between consecutive listed cities along shortest walks costs no more than following the circuit. The resulting tour $T^\ast$ costs at most $3hW+U+n\tau$, so it is optimal, and it contains every pair with score one, in the directed model with its orientation.

\paragraph{The loss of $T^\ast$.}
Two consecutive cities on a heavy path are at distance $W$: at least one of them sits at an internal vertex of the path, which can be reached only through an edge of that path, and the edge between them attains this distance. Let $E_1$ be the set of pairs with score one; then $c(E_1)=3h(W+\tau)$. Since $n=4h$, the edges of $T^\ast$ outside $E_1$ cost $c(T^\ast)-c(E_1)=U+h\tau$. For every tour $T$, the scores and labels are zero or one, so both losses charge exactly the round-trip cost of the pairs that lie in exactly one of $E_1$ and $T$; with symmetric costs, $L_2(p,T)=L_1(p,T)=2\bigl(c(T\setminus E_1)+c(E_1\setminus T)\bigr)$. In particular,
\[
 \mathrm{OPT}=3hW+U+n\tau,\qquad L_2(p,T^\ast)=L_1(p,T^\ast)=2(U+h\tau).
\]
Among optimal tours, $T^\ast$ minimizes both losses. Indeed, $c(T\setminus E_1)+c(E_1\setminus T)=c(T)-c(E_1)+2c(E_1\setminus T)$, all optimal tours have the same cost, and $E_1\setminus T^\ast$ is empty. This proves Lemma~\ref{lem:tours}.

\subsection{A smaller constant decides the matching problem}\label{app:conclude}
From the instance we can compute $R_0=3hW+D+n\tau$ without knowing which case holds. Lemmas~\ref{lem:joining} and~\ref{lem:tours} give
\[
\begin{array}{ll}
  \text{yes-instances:} & \mathrm{OPT}=R_0\quad\text{and}\quad \min_{T\in\mathcal T^\star}L_2(p,T)=\min_{T\in\mathcal T^\star}L_1(p,T)=2(D+h\tau),\\[2pt]
  \text{no-instances:} & c(T)\ge R_0+2\rho D\quad\text{for every tour }T .
\end{array}
\]
Suppose a decoder has the guarantee assumed in Theorem~\ref{thm:lower} for some $\alpha<1$, with either loss. Fix a rational $\epsilon\in(0,1/2)$ with $\alpha\le1-\epsilon$. Choose $s\ge1/\epsilon$ and $r$ so large that $1/(2\lambda)=s/(s+2)$ and $\theta=r/(r+1)$ are close to one, and then $t$ so large that $\beta_t$ is small, so that $\rho>1-\epsilon/4$. Moreover $h\tau=h/(h+1)^2\le1/4$ and $D\ge M_1=ks\ge s\ge1/\epsilon$, so $h\tau\le\epsilon D/4$.

Run the decoder and accept if the returned tour $H$ costs less than $R_0+2(1-\epsilon/2)D$. In a no-instance every tour costs at least $R_0+2\rho D>R_0+2(1-\epsilon/2)D$, so the procedure never accepts. In a yes-instance the excess $c(H)-R_0$ is nonnegative, and by the assumed guarantee its expectation is at most $2\alpha(D+h\tau)\le2(1-\epsilon)(1+\epsilon/4)D\le2(1-3\epsilon/4)D$. By Markov's inequality, the excess is at least $2(1-\epsilon/2)D$ with probability at most $(1-3\epsilon/4)/(1-\epsilon/2)$, so the procedure accepts with probability at least $\epsilon/(4-2\epsilon)$. A constant number of independent repetitions raises this probability to one half. For a deterministic decoder a single run suffices.

For fixed $\epsilon$, the parameters $s$, $r$ and $t$ are constants. The bound $|G_t|\le3^t(ks)^{(3^t-1)/2}$ shows that $\Gamma$ has polynomially many vertices and edges. Take $W=D+2m+1$. This number, every shortest-walk distance, and the denominator of $\tau$ have polynomial bit length, and computing all distances and comparing the cost of the returned tour with the threshold take polynomial time. The procedure therefore places the NP-hard gap problem of Section~\ref{app:start} in $\mathrm{RP}$, which implies $\mathrm{NP}=\mathrm{RP}$, or in $\mathrm P$ for a deterministic decoder, which implies $\mathrm P=\mathrm{NP}$. The same symmetric cost matrix and the same optimal tour $T^\ast$ serve both models.
\FloatBarrier
\section{Proof of Proposition~\ref{prop:oneway}}\label{app:oneway}
We reduce from the Hamiltonian cycle problem in directed graphs, which is NP-complete \citep{karp1972}. Since a larger $C$ weakens the guarantee, we may assume that $C$ is a positive integer. Given a directed graph without loops on the vertices $1,\ldots,k$, where $k\ge2$, put $B=W=4Ck+2$.

Build a directed graph $\Gamma$ as follows. For every $j$, add four vertices $s_j,x_j,x'_j,t_j$ and the directed path $s_j\to x_j\to x'_j\to t_j$, whose three arcs cost $W$; we call it the path of $j$. For all $i\ne j$, add an arc from $t_i$ to $s_j$, of cost one if $(i,j)$ is an arc of the given graph and of cost $B$ otherwise. Place one city at every vertex, so that $n=4k$, and let the cost from one city to another be the length of a shortest directed walk between their vertices in $\Gamma$. Every vertex can reach every other one, so these costs are finite; they are positive and satisfy the triangle inequality. Give score one to the $3k$ pairs that form the arcs of the paths, in their direction, and score zero to all other pairs.

Replacing every move of a tour by a shortest walk gives a closed walk in $\Gamma$ of the same cost that visits every vertex. The vertices $x_j$ and $x'_j$ have one entering and one leaving arc each, $s_j$ has one leaving arc, and $t_j$ has one entering arc. Hence the walk uses the three arcs of the path of $j$ equally often, say $m_j\ge1$ times, and every visit to $s_j$ continues along the whole path to $t_j$ and then leaves $t_j$ by an arc to some $s_i$. The walk therefore costs $3W\sum_jm_j$ plus the cost of $\sum_jm_j$ arcs between paths, each of which costs at least one. For an optimal tour, keeping one traversal of each path in this walk and shortcutting between them gives an optimal tour that contains every pair with score one, as the second part of the proposition requires.

If the given graph has a Hamiltonian cycle, the tour $T^\ast$ that traverses the paths in its order costs $3kW+k$, and it is optimal because $\sum_jm_j\ge k$ for every tour. It contains every pair with score one, and its only errors are the $k$ pairs between consecutive paths, each with score zero, label one and cost one. Therefore $\min_{T\in\mathcal T^\star}\eta(p,T)\le k$.

If the given graph has no Hamiltonian cycle and a tour has $m_j=1$ for every $j$, its arcs between paths visit the paths in a cyclic order, so one of them costs $B$, and the tour costs at least $3kW+k-1+B$. Otherwise $\sum_jm_j\ge k+1$ and the tour costs at least $3(k+1)W$. Either way, it costs at least $3kW+k+4Ck+1$.

Suppose a decoder has the guarantee of the proposition on such instances. Run it and accept exactly when $c(H)<3kW+k+2Ck$. If the given graph has a Hamiltonian cycle, $c(H)-\mathrm{OPT}$ is nonnegative with expectation at most $Ck$, so by Markov's inequality we accept with probability at least one half; otherwise we never accept. This decides the Hamiltonian cycle problem with one-sided error in polynomial time, so $\mathrm{NP}=\mathrm{RP}$.

\begingroup\small
\begin{thebibliography}{40}
\providecommand{\natexlab}[1]{#1}
\providecommand{\doi}[1]{\href{https://doi.org/#1}{doi:\,\nolinkurl{#1}}}

\bibitem[Antoniadis et~al.(2025)Antoniadis, Eli{\'a}{\v s}, Polak, and
  Venzin]{antoniadis}
Antonios Antoniadis, Marek Eli{\'a}{\v s}, Adam Polak, and Moritz Venzin.
\newblock Approximation algorithms for combinatorial optimization with
  predictions.
\newblock In \emph{International Conference on Learning Representations}, 2025.

\bibitem[Bampis et~al.(2023)Bampis, Escoffier, Gouleakis, Hahn, Lakis,
  Shahkarami, and Xefteris]{bampis}
Evripidis Bampis, Bruno Escoffier, Themis Gouleakis, Niklas Hahn, Kostas Lakis,
  Golnoosh Shahkarami, and Michalis Xefteris.
\newblock Learning-augmented online {TSP} on rings, trees, flowers and (almost)
  everywhere else.
\newblock In \emph{31st Annual European Symposium on Algorithms (ESA 2023)},
  volume 274 of \emph{LIPIcs}, pages 12:1--12:17, 2023.
\newblock \doi{10.4230/LIPIcs.ESA.2023.12}.

\bibitem[Bernardini et~al.(2022)Bernardini, Lindermayr, Marchetti-Spaccamela,
  Megow, Stougie, and Sweering]{bernardini}
Giulia Bernardini, Alexander Lindermayr, Alberto Marchetti-Spaccamela, Nicole
  Megow, Leen Stougie, and Michelle Sweering.
\newblock A universal error measure for input predictions applied to online
  graph problems.
\newblock In \emph{Advances in Neural Information Processing Systems},
  volume~35, 2022.

\bibitem[Birkhoff(1946)]{birkhoff}
Garrett Birkhoff.
\newblock Tres observaciones sobre el {\'a}lgebra lineal.
\newblock \emph{Universidad Nacional de Tucum{\'a}n, Revista Serie A}, 5:\penalty0 147--151, 1946.

\bibitem[Brier(1950)]{brier1950}
Glenn~W. Brier.
\newblock Verification of forecasts expressed in terms of probability.
\newblock \emph{Monthly Weather Review}, 78\penalty0 (1):\penalty0 1--3, 1950.
\newblock \doi{10.1175/1520-0493(1950)078<0001:VOFEIT>2.0.CO;2}.

\bibitem[Christofides(1976)]{christofides}
Nicos Christofides.
\newblock Worst-case analysis of a new heuristic for the travelling salesman problem.
\newblock Technical Report 388, Graduate School of Industrial Administration, Carnegie Mellon University, 1976.
\newblock Reprinted in \emph{Operations Research Forum}, 3\penalty0 (1):\penalty0 20, 2022.
\newblock \doi{10.1007/s43069-021-00101-z}.

\bibitem[Cou{\"e}toux et~al.(2017)Cou{\"e}toux, Nakache, and
  Vax{\`e}s]{couetoux}
Basile Cou{\"e}toux, Elie Nakache, and Yann Vax{\`e}s.
\newblock The maximum labeled path problem.
\newblock \emph{Algorithmica}, 78\penalty0 (1):\penalty0 298--318, 2017.
\newblock \doi{10.1007/s00453-016-0155-6}.

\bibitem[Edmonds and Johnson(1973)]{edmonds}
Jack Edmonds and Ellis~L. Johnson.
\newblock Matching, {Euler} tours and the {Chinese} postman.
\newblock \emph{Mathematical Programming}, 5\penalty0 (1):\penalty0 88--124, 1973.
\newblock \doi{10.1007/BF01580113}.

\bibitem[Eli{\'a}{\v s} et~al.(2026)Eli{\'a}{\v s}, Grandoni, Polak, and
  Vercesi]{elias}
Marek Eli{\'a}{\v s}, Fabrizio Grandoni, Adam Polak, and Eleonora Vercesi.
\newblock {TSP} with predictions: Heatmap to tour with provable guarantees.
\newblock In \emph{International Conference on Machine Learning}, volume 306 of
  \emph{PMLR}, pages 27861--27890, 2026.

\bibitem[Fathony et~al.(2018)Fathony, Behpour, Zhang, and Ziebart]{fathony}
Rizal Fathony, Sima Behpour, Xinhua Zhang, and Brian~D. Ziebart.
\newblock Efficient and consistent adversarial bipartite matching.
\newblock In \emph{International Conference on Machine Learning}, volume~80 of \emph{PMLR}, pages 1457--1466, 2018.

\bibitem[Frieze et~al.(1982)Frieze, Galbiati, and Maffioli]{frieze1982}
Alan~M. Frieze, Giulia Galbiati, and Francesco Maffioli.
\newblock On the worst-case performance of some algorithms for the asymmetric traveling salesman problem.
\newblock \emph{Networks}, 12\penalty0 (1):\penalty0 23--39, 1982.
\newblock \doi{10.1002/net.3230120103}.

\bibitem[Fu et~al.(2021)Fu, Qiu, and Zha]{fu}
Zhang-Hua Fu, Kai-Bin Qiu, and Hongyuan Zha.
\newblock Generalize a small pre-trained model to arbitrarily large {TSP}
  instances.
\newblock In \emph{AAAI Conference on Artificial Intelligence}, volume~35,
  pages 7474--7482, 2021.
\newblock \doi{10.1609/aaai.v35i8.16916}.

\bibitem[Gneiting and Raftery(2007)]{gneiting}
Tilmann Gneiting and Adrian~E. Raftery.
\newblock Strictly proper scoring rules, prediction, and estimation.
\newblock \emph{Journal of the American Statistical Association}, 102\penalty0
  (477):\penalty0 359--378, 2007.
\newblock \doi{10.1198/016214506000001437}.

\bibitem[Gouleakis et~al.(2023)Gouleakis, Lakis, and Shahkarami]{gouleakis}
Themistoklis Gouleakis, Konstantinos Lakis, and Golnoosh Shahkarami.
\newblock Learning-augmented algorithms for online {TSP} on the line.
\newblock In \emph{AAAI Conference on Artificial Intelligence}, volume~37,
  pages 11989--11996, 2023.
\newblock \doi{10.1609/aaai.v37i10.26414}.

\bibitem[Gr{\"o}tschel et~al.(1993)Gr{\"o}tschel, Lov{\'a}sz, and
  Schrijver]{gls}
Martin Gr{\"o}tschel, L{\'a}szl{\'o} Lov{\'a}sz, and Alexander Schrijver.
\newblock \emph{Geometric Algorithms and Combinatorial Optimization}.
\newblock Springer, second edition, 1993.
\newblock \doi{10.1007/978-3-642-78240-4}.

\bibitem[Gr{\"u}nwald and Dawid(2004)]{grunwald}
Peter~D. Gr{\"u}nwald and A.~Philip Dawid.
\newblock Game theory, maximum entropy, minimum discrepancy and robust {B}ayesian decision theory.
\newblock \emph{The Annals of Statistics}, 32\penalty0 (4):\penalty0 1367--1433, 2004.
\newblock \doi{10.1214/009053604000000553}.

\bibitem[Hall(1935)]{hall}
Philip Hall.
\newblock On representatives of subsets.
\newblock \emph{Journal of the London Mathematical Society}, 10:\penalty0 26--30, 1935.
\newblock \doi{10.1112/jlms/s1-10.37.26}.

\bibitem[Joshi et~al.(2019)Joshi, Laurent, and Bresson]{joshi}
Chaitanya~K. Joshi, Thomas Laurent, and Xavier Bresson.
\newblock An efficient graph convolutional network technique for the travelling
  salesman problem.
\newblock \emph{arXiv:1906.01227}, 2019.

\bibitem[Karp(1972)]{karp1972}
Richard~M. Karp.
\newblock Reducibility among combinatorial problems.
\newblock In Raymond~E. Miller and James~W. Thatcher, editors, \emph{Complexity of Computer Computations}, pages 85--103. Plenum Press, 1972.
\newblock \doi{10.1007/978-1-4684-2001-2_9}.

\bibitem[Karp(1979)]{karp1979}
Richard~M. Karp.
\newblock A patching algorithm for the nonsymmetric traveling-salesman problem.
\newblock \emph{SIAM Journal on Computing}, 8\penalty0 (4):\penalty0 561--573, 1979.
\newblock \doi{10.1137/0208045}.

\bibitem[Karpinski et~al.(2015)Karpinski, Lampis, and Schmied]{karpinski}
Marek Karpinski, Michael Lampis, and Richard Schmied.
\newblock New inapproximability bounds for {TSP}.
\newblock \emph{Journal of Computer and System Sciences}, 81\penalty0
  (8):\penalty0 1665--1677, 2015.
\newblock \doi{10.1016/j.jcss.2015.06.003}.

\bibitem[Lin et~al.(2026)Lin, Mei, and Zhang]{lin2026heataco}
Bo-Cheng Lin, Yi Mei, and Mengjie Zhang.
\newblock {HeatACO}: A heatmap-guided {Max--Min} ant system for large-scale
  travelling salesman problems.
\newblock \emph{arXiv:2601.19041}, 2026.

\bibitem[Lykouris and Vassilvitskii(2018)]{lykouris}
Thodoris Lykouris and Sergei Vassilvitskii.
\newblock Competitive caching with machine learned advice.
\newblock In \emph{International Conference on Machine Learning}, volume~80 of
  \emph{PMLR}, pages 3296--3305, 2018.

\bibitem[Min et~al.(2023)Min, Bai, and Gomes]{utsp}
Yimeng Min, Yiwei Bai, and Carla~P. Gomes.
\newblock Unsupervised learning for solving the travelling salesman problem.
\newblock In \emph{Advances in Neural Information Processing Systems},
  volume~36, 2023.

\bibitem[Mitzenmacher and Vassilvitskii(2020)]{mitzenmacher}
Michael Mitzenmacher and Sergei Vassilvitskii.
\newblock Algorithms with predictions.
\newblock In Tim Roughgarden, editor, \emph{Beyond the Worst-Case Analysis of
  Algorithms}, pages 646--662. Cambridge University Press, 2020.
\newblock \doi{10.1017/9781108637435.037}.

\bibitem[Petrank(1994)]{petrank}
Erez Petrank.
\newblock The hardness of approximation: Gap location.
\newblock \emph{Computational Complexity}, 4\penalty0 (2):\penalty0 133--157,
  1994.
\newblock \doi{10.1007/BF01202286}.

\bibitem[Purohit et~al.(2018)Purohit, Svitkina, and Kumar]{purohit}
Manish Purohit, Zoya Svitkina, and Ravi Kumar.
\newblock Improving online algorithms via {ML} predictions.
\newblock In \emph{Advances in Neural Information Processing Systems},
  volume~31, 2018.

\bibitem[Qiu et~al.(2022)Qiu, Sun, and Yang]{dimes}
Ruizhong Qiu, Zhiqing Sun, and Yiming Yang.
\newblock {DIMES}: A differentiable meta solver for combinatorial optimization
  problems.
\newblock In \emph{Advances in Neural Information Processing Systems},
  volume~35, 2022.

\bibitem[Schrijver(2003)]{schrijver}
Alexander Schrijver.
\newblock \emph{Combinatorial Optimization: Polyhedra and Efficiency}.
\newblock Springer, 2003.

\bibitem[Sun and Yang(2023)]{difusco}
Zhiqing Sun and Yiming Yang.
\newblock {DIFUSCO}: Graph-based diffusion solvers for combinatorial
  optimization.
\newblock In \emph{Advances in Neural Information Processing Systems},
  volume~36, 2023.

\bibitem[Svensson et~al.(2020)Svensson, Tarnawski, and V{\'e}gh]{stv}
Ola Svensson, Jakub Tarnawski, and L{\'a}szl{\'o}~A. V{\'e}gh.
\newblock A constant-factor approximation algorithm for the asymmetric
  traveling salesman problem.
\newblock \emph{Journal of the ACM}, 67\penalty0 (6), 2020.
\newblock \doi{10.1145/3424306}.

\bibitem[von Neumann(1928)]{vonneumann}
John von Neumann.
\newblock Zur {T}heorie der {G}esellschaftsspiele.
\newblock \emph{Mathematische Annalen}, 100\penalty0 (1):\penalty0 295--320, 1928.
\newblock \doi{10.1007/BF01448847}.

\bibitem[Xia et~al.(2024)Xia, Yang, Liu, Liu, Song, and Bian]{xia}
Yifan Xia, Xianliang Yang, Zichuan Liu, Zhihao Liu, Lei Song, and Jiang Bian.
\newblock Position: Rethinking post-hoc search-based neural approaches for
  solving large-scale traveling salesman problems.
\newblock In \emph{International Conference on Machine Learning}, volume~235 of
  \emph{PMLR}, pages 54178--54190, 2024.

\bibitem[Zhou et~al.(2025)Zhou, Ju, and Moura]{zhou}
Lejun Zhou, Yi Ju, and Scott Moura.
\newblock Learning-guided local search for asymmetric traveling salesman problem.
\newblock In \emph{2nd AI for Math Workshop at the International Conference on Machine Learning}, 2025.

\end{thebibliography}
\endgroup
\end{document}